# The Price of Protection Against Adverse Residual Correlations

William S. Smyth

*School of Computing, Engineering and Intelligent Systems, Ulster University, UK*

## Abstract

Our study concerns a manager who has been asked to protect a minimum-variance portfolio against correlations that prove worse than estimated. Protection means a reduction in worst-case variance, where the worst case keeps each asset's variance and its covariance with an index of the same assets and lets the remaining (residual) correlations turn as adverse as possible. Worst-case variance is defined by an optimisation over correlation matrices, not by a formula. We derive a simple formula that never understates it, give the best possible guarantee of its accuracy and show when a portfolio chosen with it is truly optimal. To our knowledge all three are new. To obtain protection the manager can tighten the limit on total long and short positions (gross tightening) or keep it and change the mix of holdings (reallocation). Either remedy raises the portfolio's estimated variance, and the percentage increase is the price of protection. Reallocation delivers every level of protection that gross tightening can and never at a higher price. It also delivers protection that gross tightening cannot. A small amount of protection typically costs very little under reallocation because the price grows with the square of the amount. Under gross tightening a fund at its limit typically pays in proportion to the amount. In an application to United States equities reallocation halved worst-case variance at four decisions in five and gross tightening at fewer than one in ten. Where reallocation did so, it lowered realised variance by about 30%.

## 1. Introduction

A fund that is managed for low variance holds positions that offset one another, and its estimated variance is low for that reason. How well the positions offset depends on the correlations among the assets, and those correlations are estimated from past returns. If the correlations

*Email address:* w.smyth@ulster.ac.uk (William S. Smyth)

prove less favourable than the estimates, the variance of the portfolio can be well above the figure for which it was built.

Our study is built around a manager whose risk committee has raised this concern. The committee is willing to accept the estimated volatility of each asset and the estimated exposure of each asset to a common index. It has less confidence in what remains. Once the index has been allowed for, each asset is left with a residual return, and the offsetting positions rest largely on the estimated correlations among these residual returns. The committee therefore asks the manager to change the portfolio so that its variance would be lower if the residual correlations proved adverse.

The manager can respond in two ways. The first is to reduce gross exposure, which is a familiar instrument of risk control. Gross exposure is the sum of the long and short positions of a fund as a proportion of its capital. A fund with long positions of £125 and short positions of £25 for every £100 of capital has gross exposure of 150%. If that is also its limit, the committee can lower the limit to 148% and oblige the manager to cut each side by £1. The fund remains fully invested and becomes smaller in gross terms. The effect on the risk that concerns the committee is indirect, however. It depends on which positions the manager closes, and buying back a short position can remove a hedge on which the portfolio relied.

The second response leaves the gross limit where it is. The committee states the reduction that it requires in the risk itself, and the manager changes the mix of holdings until that reduction is achieved. We call the first policy *gross tightening* and the second *reallocation*. The purpose of this paper is to establish how much protection each policy can deliver and what each policy costs.

Cost has a precise meaning here. The fund is run under a gross limit and possibly under other restrictions, and we refer to these together as its mandate. The manager begins with the portfolio that has the lowest variance under the covariance estimate among all portfolios that the mandate allows. We call the variance of a portfolio under that estimate its fitted variance. Any portfolio that gives the committee more protection has a higher fitted variance than the one with which the manager began, and we call the increase the *price of protection*. The price can be calculated before any trade is made, because it depends only on the covariance estimate and on the mandate.

Protection needs a precise meaning as well. We hold fixed the quantities that the committee accepts, which are the variance of each asset and the covariance of each asset with the index. The index is an internal one. By this we mean that it is formed with fixed positive weights from the same assets that the fund may hold. The correlations among the residual returns are then allowed to take any values that are consistent with the quantities held fixed. The largest variance that the portfolio can have over all such correlations is its *worst-case variance*, and for brevity we also call it the stress on the portfolio. A given amount of protection is a given reduction in the worst-case variance. Because the index is built from the assets themselves, the residual returns weighted by the index weights must sum to zero. This identity limits how adverse the residual correlations can be. The residual returns cannot all move together, for instance, and for some portfolios the identity rules out the pattern of correlations that would otherwise do the most damage.

Our first set of results concerns the worst-case variance itself. It is defined by an optimisation over correlation matrices, which is a semidefinite programme, and not by a formula in the holdings. We show that it never exceeds a quantity that can be calculated by sorting. The quantity has two parts. One part is the square of the exposure of the portfolio to the index, which no residual correlation can alter. The other part is the square of a distance that measures how far the holdings are from a multiple of the index. A portfolio that holds a multiple of the index has no residual risk at all, so this distance is the natural measure of the residual positions that remain. It is a sum of absolute differences between the holdings and the multiple, each weighted by the residual volatility of the asset. The multiple that makes the distance smallest is a weighted median of the ratios of the holdings to the index weights. We refer to the resulting quantity as the bound. A limit on the bound can be imposed on a portfolio through linear constraints and a single second-order cone.

The usefulness of the bound depends on how close it is to the worst-case variance, and we settle this in three ways. We prove a lower bound of the same form and find the best possible constant in it, which we call the sharp constant. By the residual weight of an asset we mean its index weight multiplied by its residual volatility. The sharp constant depends only on how residual weight is spread across the assets, and it is close to one unless a single asset dominates. The two bounds also provide a test of whether a given stress limit can be met. Proposition 1 then identifies exactly the portfolios at which the bound and the worst-case variance coincide. Finally we give an optimality condition. It is both necessary and sufficient for a portfolio chosen under a stress limit on the bound to be optimal under the same limit on the worst-case variance itself. When the condition holds, an adverse correlation matrix of rank at most three is enough to produce the worst case. The condition can be checked by solving a single semidefinite feasibility problem. Where an exact calculation is wanted throughout, we also provide a formulation of the exact problem in reduced dimension. To our knowledge the bound, the sharp constant and the optimality condition are all new.

Our second set of results compares what the two policies can deliver. Reallocation can always reproduce the portfolio at which gross tightening arrives, because that portfolio respects the original gross limit and meets the committee's requirement. It follows that reallocation delivers every reduction that gross tightening delivers and that its price is never higher. The reverse does not hold. A minimum-variance portfolio with no short positions is the clearest case. Lowering its gross limit changes nothing until the limit falls below 100%, and at that point full investment is no longer possible. A change in the relative sizes of its long positions can nevertheless reduce its worst-case variance substantially. More generally we characterise the largest reduction that each policy can achieve, and both maxima can be calculated before the committee chooses its target. The same reasoning applies to any other route that the committee might prescribe. We use one such route as a further point of comparison. In it the manager replaces a fraction of the portfolio by the index itself, and the identity satisfied by the residuals gives the worst-case variance along this route in closed form.

Our third set of results concerns the price of a small reduction. The starting portfolio has the lowest fitted variance available at its gross limit. Small changes in the mix of holdings at that limit can therefore be made at no first-order cost in fitted variance. If some change of this kind lowers the worst-case variance, the price of a reduction under reallocation grows with the square of the reduction. Gross tightening behaves differently when the fund is already at its limit. The shadow price of the limit is the rate at which the lowest available fitted variance falls as the limit is raised. If the shadow price is positive, lowering the limit raises fitted variance from the first step. Provided the tightening also reduces the worst-case variance from the first step, its price grows in proportion to the reduction. The ratio of the two prices therefore increases in inverse proportion to the size of the reduction. We derive the leading term of each price and show how both can be calculated from the starting portfolio.

This advantage of reallocation depends on the manager having some freedom to adjust. Suppose that the other restrictions in the mandate leave no change of holdings that is costless to first order and that also reduces the worst-case variance. The price of reallocation is then proportional to the reduction as well. Section 5 presents an example with four stocks and a fixed exposure to a trading signal in which one additional restriction has exactly this effect.

We examine the size of these effects in an application to equities in the United States that is built to be demanding. At intervals of 22 trading days over twenty-three years we select twenty constituents of the S&P 500 that form two groups such that the stocks within each group have moved closely together once the index is allowed for. The fund is measured against a single-index model, which leaves that dependence out, and the committee requires the worst-case variance of the minimum-variance portfolio to be halved. Reallocation was able to meet this requirement at about four decisions in five. A tighter gross limit was able to meet it at fewer than one decision in ten, and replacing part of the portfolio by the index fell well short of reallocation as well. Wherever one of these simpler routes worked, reallocation met the same limit at a lower price, and the saving was typically more than a quarter. At the starting portfolios the bound was never more than one per cent above the exact worst-case variance. Wherever the worst-case variance could be halved, the optimality condition confirmed that the portfolio chosen with the bound was optimal for the exact problem. The prices of small reductions followed the linear and quadratic terms that the theory predicts. Over the 22 trading days after each decision the portfolios protected by reallocation had realised variance about 30% lower than the portfolios that they replaced.

For a risk committee the practical consequence is that the policies can be compared before any trade is made. The committee first decides which features of the covariance estimate it is prepared to rely on. It can then see how much protection each policy is able to deliver and what each will cost. In particular it can see when a tighter gross limit is an expensive way of obtaining protection that a change in the mix of holdings would provide for very little. To our knowledge this is the first study to put a price on protection against adverse residual correlations and to compare a limit on gross exposure with a limit on the risk itself on that basis.

## *1.1. Relation to earlier work*

The setting is the minimum-variance problem (Markowitz, 1952) with returns represented by an index and a residual (Sharpe, 1963). When the index is formed from the assets themselves, the residuals weighted by the index weights sum to zero. We take this consistency relation as given from Malevergne and Sornette (2007). Its consequence for our purposes is that every admissible residual correlation matrix sends one known vector to zero. The correlation matrices that do so form a face of the set of all correlation matrices, and faces of this kind have been studied in matrix analysis and in the theory of the maximum-cut problem. Delorme and Poljak (1993) show that such a face is nonempty exactly when no entry of the vector exceeds the sum of the others in absolute value. Laurent and Poljak (1995) call a vector with this property balanced and state the result for correlation matrices, and Saunderson et al. (2012) place it in the context of matrix decompositions. In our terms the condition says that no single asset may carry more than half of the total residual weight. Laurent and Poljak (1996) characterise the vectors that span the null space of some correlation matrix and show that a balanced vector is always sent to zero by a correlation matrix of rank at most two. Barrett and Pierce (2003) describe the face completely for four variables.

This literature establishes when admissible correlations exist and what the set of them looks like. It does not consider the variance of a portfolio over that set. To our knowledge the bound on that variance in terms of a weighted median, the sharp constant and the optimality condition are new, and they fill that gap. The proofs rest on the balance condition, which we use twice. It establishes that an admissible residual correlation matrix exists, and it later establishes whether the residual returns can still balance once a specified adverse pattern has been imposed on the positions held.

The idea of computing the worst-case risk of a portfolio when the covariance matrix is only partly known goes back to Lobo and Boyd (2000), who place bounds on the individual entries of the matrix and solve a semidefinite programme. Related formulations treat value at risk when only bounds on the moments are available (El Ghaoui et al., 2003) and portfolio selection when the parameters of a factor model lie in specified uncertainty sets (Goldfarb & Iyengar, 2003). Cai et al. (2025) derive worst-case values of target semivariances under distributional uncertainty and use them in portfolio selection. The literature is surveyed by Kolm et al. (2014) and Ghahtarani et al. (2022). Waga et al. (2025) build the absence of arbitrage into the uncertainty set of a robust factor model, and our uncertainty set is likewise shaped by a structural condition, which is the identity satisfied by the residuals of an internal index.

Closer to our setting is the work on dependence uncertainty. Bernard et al. (2017) bound the risk of a sum when the joint distribution of each component with a common factor is known and the remaining dependence is left unspecified. Pham et al. (2022) study the effect of model uncertainty on diversification in a dynamic setting. Packham and Woebbeking (2019) construct adverse correlation scenarios from a factor model for the correlations themselves and use them to stress a given portfolio. Our worst case can be read as a second-moment counterpart of the partially specified factor model, with two differences. The factor is an index of the same assets, so the residual correlations must also satisfy the consistency relation, and the holdings are chosen by the manager and are not given in advance.

The cost of protection against adverse parameters is a central theme of robust optimisation (Bertsimas & Sim, 2004), and Gregory et al. (2011) study the cost of robustness in portfolio selection when expected returns are uncertain. In portfolio choice it is common to control exposure by restricting a norm of the holdings (DeMiguel et al., 2009; Fan et al., 2012), and the penalties that Ho et al. (2015) derive under covariance uncertainty involve products of absolute positions. The weighted sum of absolute positions in our bound therefore has precedents. For regression problems Bertsimas and Copenhaver (2018) characterise when protection against a set of adverse data is equivalent to a penalty on the decision variables. In our problem the bound plays the part of the penalty, and the sharp constant measures how far it can be from the worst-case variance. What is distinctive in our penalty comes from the index. Any multiple of the index can be removed from a portfolio without changing its residual, so the quantity penalised is the distance of the holdings from the nearest multiple of the index.

Restrictions on holdings are known to protect against estimation error, and Jagannathan and Ma (2003) explain why by relating portfolio constraints to changes in the covariance estimate. Estimation error in the minimum-variance portfolio is also addressed directly, for example by the shrinkage estimator of the portfolio weights that Bodnar et al. (2018) derive for high dimensions. Our approach is different in kind. We take the covariance estimate as given, whatever its source, and we price protection against the part of it in which the committee has least confidence. Where an investment strategy requires particular exposures to be preserved (Kim et al., 2014), we impose the same requirement on every policy, as we do for the trading signal in Section 5.

The comparison of prices for small reductions draws on the sensitivity analysis of optimisation problems (Bonnans & Shapiro, 2000). Convex duality identifies the marginal value of a constraint (Boyd & Vandenberghe, 2004, Section 5.6), and Best and Grauer (1990) describe the intervals over which the set of binding constraints of a constrained portfolio stays the same. The case of interest to us is the one in which zero is the only multiplier on the new constraint at the starting portfolio. First-order theory then gives a price of zero and says nothing more, so the comparison has to rest on second-order terms. We derive the second-order price over the changes of holdings that are costless to first order, allowing for assets that are not held and for ties in the weighted median.

The paper is organised as follows. Section 2 defines the worst-case variance, the bound, the policies and the reductions that each can attain. Section 3 establishes the sharp constant, the optimality condition and the exact formulation. Section 4 derives the prices of small reductions, and Section 5 illustrates them in an example with four stocks. Section 6 reports the application to equities, and Section 7 concludes. The proofs that are not given in the text are in Appendices A and B. The supplementary material contains further results and the construction of the application.

## 2. The stress measure and the policies

### *2.1. What the stress calculation holds fixed*

Let $r$ denote the centred returns on $N \geq 3$ assets, and let $a$ be a vector of strictly positive index weights with $\mathbf{1}^\top a = 1$. Given a covariance matrix $\Sigma \succeq 0$ of the returns, write

$$\sigma_I^2 = a^\top \Sigma a > 0, \qquad b = \frac{\Sigma a}{\sigma_I^2}, \qquad c = \sigma_I b, \qquad d_i^2 = \Sigma_{ii} - c_i^2 > 0. \tag{1}$$

Here $\sigma_I^2$ is the variance of the index, $b$ is the vector of asset betas with respect to the index, and $d_i$ is the residual volatility of asset $i$. The assumption $d_i > 0$ for every asset holds whenever $\Sigma$ is positive definite, since no asset is then a multiple of the index. Set $D = \operatorname{diag}(d_1, \ldots, d_N)$ and $w = Da$.[1] We call $w_i = d_i a_i$ the *residual weight* of asset $i$.

The index return is $f = a^\top r$, and the residual returns are $e = r - bf$. Since $a^\top b = 1$, the residuals satisfy $a^\top e = 0$ whatever the returns. We refer to this as the index identity. If $K$ is the correlation matrix of the residuals, their covariance matrix is $DKD$, and the identity requires $DKDa = 0$, which is $Kw = 0$. The admissible residual correlation matrices and the return covariance matrices that they generate are therefore

$$\mathcal{K} = \{K = K^\top \succeq 0 :\ \operatorname{diag} K = \mathbf{1},\ Kw = 0\}, \qquad V(K) = cc^\top + DKD. \tag{2}$$

Every $V(K)$ has the same diagonal as $\Sigma$ and the same covariances with the index, since $V(K)a = \Sigma a$. Conversely, if a positive semidefinite matrix has those two properties, regression on $f$ leaves a positive semidefinite residual covariance after subtraction of $cc^\top$, and scaling that matrix on both sides by $D^{-1}$ recovers a member of $\mathcal{K}$. The set $\mathcal{K}$ therefore describes exactly the covariance matrices that agree with $\Sigma$ on the quantities that the committee accepts. In the terminology of matrix analysis, $\mathcal{K}$ is the face of the set of correlation matrices that is determined by the null vector $w$ (Laurent & Poljak, 1995, 1996).

A minimum-variance portfolio may owe much of its low fitted variance to many small offsets among the residual returns. The restrictions in (2) allow those offsets to disappear or to reverse as far as the index identity permits. Had we varied the full correlation matrix subject only to its diagonal, the risk of the index and the betas of the assets would have changed as well. Any model that satisfies the stated conditions can supply the covariance estimate from which the manager starts.

### *2.2. When admissible correlations exist*

A correlation matrix $K$ is the matrix of inner products of unit vectors $\omega_1, \ldots, \omega_N$, one for each asset, and $Kw = 0$ holds exactly when $\sum_i w_i \omega_i = 0$. The residual weights therefore act as the lengths of the sides of a closed polygon. Segments of lengths $\ell_i \geq 0$ can be arranged to close exactly when no segment is longer than all the others together, that is, when

$$2 \max_i \ell_i \leq \sum_i \ell_i, \tag{3}$$

and they can then be made to close in a plane. More generally, the possible lengths of the resultant of the segments fill the interval from $[2 \max_i \ell_i - \sum_i \ell_i]_+$ to $\sum_i \ell_i$, where $[t]_+ = \max\{t, 0\}$.

[1] We use diag to form a diagonal matrix from a vector and to extract the diagonal of a matrix.

Indeed, adding a segment of length $l$ to a resultant of length $r$ gives every length in $[|r-l|, r+l]$, and taking the union as $r$ varies over the preceding interval proves the assertion by induction.

**Lemma 1** (Balance)**.** *The set $\mathcal{K}$ is nonempty exactly when $2\max_i w_i \leq \sum_i w_i$. Equality leaves a single matrix, which has rank one. If some $V(K_0)$ with $K_0 \in \mathcal{K}$ is positive definite, then $2\max_i w_i < \sum_i w_i$.*

*Proof.* Apply (3) to $w$. When $w_j = \sum_{i \neq j} w_i$, equality in the triangle inequality forces $\omega_i = -\omega_j$ for every $i \neq j$. All inner products are then determined and $V(K)$ has rank at most two. Since $N \geq 3$, positive definiteness rules this out. □

The first statement of the lemma is due to Delorme and Poljak (1993, Theorem 3.2), and a vector that satisfies the inequality is called balanced (Laurent & Poljak, 1995). The planar arrangement shows that a balanced vector is sent to zero by a correlation matrix of rank at most two, which is Lemma 5.3 of Laurent and Poljak (1996). We give the short geometric argument because the same polygon reappears in the results that follow.

Let $K_0 \in \mathcal{K}$ be the fitted residual correlation matrix, and assume throughout that the fitted covariance matrix $V = V(K_0)$ is positive definite. We refer to the strict inequality in Lemma 1 as *strict balance*. Since $K_0 w = 0$ and $cc^\top$ has rank one, positive definiteness of $V$ requires $K_0$ to have rank $N-1$, and the index term then restores the missing direction because $a^\top c = \sigma_I > 0$. Strict balance is also sufficient for $\mathcal{K}$ to contain a matrix of rank $N-1$ (Laurent & Poljak, 1996, Theorem 2.6). A sample with fewer observations than assets may have further null directions that require regularisation, whereas $Kw = 0$ holds by construction at any sample size.

### 2.3. Fitted variance, worst-case variance and the bound

For portfolio weights $x$, define

$$B(x) = x^\top V x, \tag{4}$$

$$H(x) = \max_{K \in \mathcal{K}} (Dx)^\top K (Dx), \tag{5}$$

$$W(x) = (c^\top x)^2 + H(x), \tag{6}$$

$$L(x) = \min_{z \in \mathbb{R}} \|D(x - za)\|_1 = \min_{z \in \mathbb{R}} \sum_i w_i |x_i/a_i - z|, \tag{7}$$

$$U(x) = (c^\top x)^2 + L(x)^2. \tag{8}$$

Here $B$ is the fitted variance of the portfolio. The quantity $H$ is the largest residual variance that the portfolio can have over the admissible correlations, and $W$ is the worst-case variance, which is the largest total variance consistent with (2). We also call $W(x)$ the stress on the portfolio $x$. For given holdings the index contribution $(c^\top x)^2$ is the same for every admissible $K$. A change of holdings can nevertheless reduce stress through a reduction in index exposure as well as through the residual term, unless the mandate fixes that exposure.

The quantity $L(x)$ is a distance. It measures how far the holdings are from a multiple $za$ of the index, with each difference weighted by the residual volatility of the asset. A minimiser $z$ in (7) is a weighted median of the ratios $x_i/a_i$ with weights $w_i$. A weighted median is a value such that the ratios below it carry at most half of the total weight and the ratios above it carry at most half. There may be more than one. The value of $L$ is therefore found by sorting the ratios. The multiple $z$ is the amount of the index that is removed from the holdings, and in general it differs from the beta of the portfolio.

The function $U$ is the bound of the Introduction, and it follows from the index identity in two steps. Removing a multiple of the index from the holdings leaves the residual of the portfolio unchanged, because the index has no residual. For unit vectors $\omega_i$ with Gram matrix $K \in \mathcal{K}$ and for every $z$ we therefore have

$$\left\| \sum_i d_i x_i \omega_i \right\|_2 = \left\| \sum_i d_i (x_i - z a_i) \omega_i \right\|_2 \leq \sum_i d_i |x_i - z a_i|.$$

The squared norm on the left is $(Dx)^\top K (Dx)$. Taking the minimum over $z$ on the right and the maximum over $K$ on the left gives $H(x) \leq L(x)^2$, and hence

$$B(x) \leq W(x) \leq U(x). \tag{9}$$

Both $W$ and $U$ are finite and convex. The first is a maximum of positive semidefinite quadratic forms, and the second adds the square of a nonnegative convex distance to the squared index exposure. At the index itself all three variances equal $\sigma_I^2$.

### *2.4. When the bound is attained*

Write $A_d(x) = \sum_i d_i |x_i|$ for gross exposure weighted by residual volatility. Without the restriction $Kw = 0$ the largest residual variance would be $A_d(x)^2$, which is attained by assigning the same unit vector to every long position and its negative to every short position. The index identity changes this in two ways. A multiple of the index can first be removed from the holdings, which leaves the smaller weighted gross exposure $L(x)$. The adverse alignment of the remaining positions is then possible only if the other assets have enough residual weight to balance it. The next result states exactly when they do.

For any $z$ let $Z = \{i : x_i = za_i\}$ be the set of assets whose holdings equal the multiple $z$ of their index weights. We say that these assets are tied at $z$. Put[2]

$$w_Z = \sum_{i \in Z} w_i, \quad m_Z = \max_{i \in Z} w_i, \quad I_z = \left| \sum_{i \notin Z} w_i \,\mathrm{sgn}(x_i - za_i) \right|.$$

The quantity $I_z$ is the imbalance in residual weight between the assets held above the multiple and those held below it.

**Proposition 1** (Equality at fixed holdings)**.** *A scalar $z$ minimises* (7) *exactly when $I_z \leq w_Z$. For any such minimiser,*

$$W(x) = U(x) \quad \Longleftrightarrow \quad [2m_Z - w_Z]_+ \leq I_z \leq w_Z. \tag{10}$$

*In particular, let $w_+, w_-, w_0$ be the sums of $w_i$ over the long positions, the short positions and the assets not held, and let $m_0$ be the largest residual weight among the assets not held. The index identity leaves the unrestricted maximum $A_d(x)^2$ attainable exactly when*

$$[2m_0 - w_0]_+ \leq |w_+ - w_-| \leq w_0. \tag{11}$$

The proof is in Appendix A. Attaining the bound requires the unit vectors of all assets that are not tied to coincide up to the signs of $x_i - za_i$. Their weighted resultant has length $I_z$, and the tied assets, which contribute nothing to the residual of the portfolio, must cancel it. The interval in (10) is the set of resultant lengths that the tied assets can produce.

### *2.5. The mandate and the two policies*

Let $\mathcal{X}(G)$ be the nonempty polyhedron

$$\mathcal{X}(G) = \{x : \mathbf{1}^\top x = 1,\ Ax = h,\ Fx \leq k,\ \|x\|_1 \leq G\}, \quad G \geq 1. \tag{12}$$

The first constraint is full investment and the last is the gross limit. The rows of $A$ can fix exposures to factors or to trading signals, and the inequalities can impose bounds on individual positions. Let $x(g)$ minimise $B$ on $\mathcal{X}(g)$ whenever that set is nonempty, and put $x_0 = x(G)$. We call $x_0$ the starting portfolio. Throughout a comparison we use the same stress measure $S$, which is either $W$ or $U$. The committee requires a reduction $\delta > 0$ in stress, so that the stress limit is $\bar{S} = S(x_0) - \delta$. For a proportional reduction $r_0$ we take $\delta = r_0 S(x_0)$.[3]

[2] For an empty set we take both the total weight and the maximum weight to be zero.

[3] Reductions are expressed in units of variance. A reduction of 1% in variance is a reduction of about 0.50% in volatility.

Under *reallocation* the manager keeps the gross limit $G$ and solves

$$\pi_R(\delta) = \min_{x \in \mathcal{X}(G),\ S(x) \leq \bar{S}} \{B(x) - B(x_0)\}. \tag{13}$$

Under *gross tightening* the manager minimises fitted variance under progressively lower gross limits and stops at the first limit at which the resulting portfolio meets the stress limit. Define

$$g_\delta = \max\{g \leq G : \mathcal{X}(g) \neq \varnothing,\ S(x(g)) \leq \bar{S}\}, \qquad \pi_G(\delta) = B(x(g_\delta)) - B(x_0). \tag{14}$$

The gross limit constrains the sum of the absolute portfolio weights and leaves the individual positions free to change at each step. Stress can rise as well as fall along this path. Continuity of $x(g)$ on the feasible interval implies that stress equals $\bar{S}$ at the first crossing $g_\delta$. If there is no crossing, gross tightening cannot meet the stress limit.

**Proposition 2** (Ordering of costs)**.** *Whenever* (14) *is feasible,* $0 \leq \pi_R(\delta) \leq \pi_G(\delta)$. *Equality of the two costs holds precisely when* $x(g_\delta)$ *solves* (13).

*Proof.* The portfolio reached by gross tightening belongs to the feasible set of (13). Strict convexity gives a unique solution. Since $\mathcal{X}(g)$ expands with $g$, the largest feasible $g$ also gives the smallest fitted cost achievable by gross tightening. □

### 2.6. Moving towards the index

A third route is simpler than either policy. When the index itself satisfies the mandate, the manager can replace a fraction $t$ of the starting portfolio by the index and hold $x_t = (1 - t)x_0 + ta$ with $0 \leq t \leq 1$. The index identity gives the stress along this line in closed form. Since $KDa = Kw = 0$ for every admissible $K$, the residual term scales with $(1 - t)^2$, and $c^\top a = \sigma_I$ gives

$$W(x_t) = \left[(1 - t)c^\top x_0 + t\sigma_I\right]^2 + (1 - t)^2 H(x_0). \tag{15}$$

Once $W(x_0)$ is known, the first point on the line that meets a stress limit is therefore the smaller admissible root of a quadratic equation. Write $\beta_0 = b^\top x_0$ for the beta of the starting portfolio and $H_0 = H(x_0)$. When $H_0 > 0$, $\beta_0 \leq 1$ and $\sigma_I^2 \beta_0(1 - \beta_0) \leq H_0$, the least stress on the line is

$$\min_{0 \leq t \leq 1} W(x_t) = \frac{\sigma_I^2 H_0}{H_0 + \sigma_I^2(1 - \beta_0)^2}, \tag{16}$$

and otherwise it is attained at one of the two end points. Fitted variance is nondecreasing along the line by convexity and the optimality of $x_0$. We write $\pi_I(\delta)$ for the increase in fitted variance at the first point that meets the stress limit. Every $x_t$ belongs to $\mathcal{X}(G)$, so the argument of Proposition 2 gives $\pi_R(\delta) \leq \pi_I(\delta)$, and the same ordering holds when the manager is allowed to choose the cheaper of this route and gross tightening.

### 2.7. *Attainable reductions*

Let $g_{\min}$ be the smallest feasible gross limit. For a fixed stress measure $S$ define

$$r_R^* = 1 - \frac{\min_{x \in \mathcal{X}(G)} S(x)}{S(x_0)}, \qquad r_G^* = 1 - \frac{\min_{g_{\min} \le g \le G} S(x(g))}{S(x_0)}. \tag{17}$$

These are the largest proportional reductions that reallocation and gross tightening can deliver. Both can be calculated from the starting estimate and the mandate before a target is chosen, and (16) gives the corresponding maximum for a move towards the index.

**Corollary 1** (Attainable reductions)**.** *We have* $0 \le r_G^* \le r_R^* < 1$. *Either policy can meet precisely the proportional reductions from zero up to its own maximum. If* $x_0$ *has no short positions, then* $r_G^* = 0$.

*Proof.* The feasible portfolios form a compact set containing the continuous path $x(g)$. Both include $x_0$, and $S(x) \ge B(x) \ge B(x_0) > 0$ on the set. The minima are attained, so each minimum meets all less demanding limits. Continuity along the path, or along the segment from $x_0$ to a stress minimiser, also gives equality at every intermediate level. A fully invested $x_0$ without short positions has gross exposure one. It remains optimal at every feasible lower gross limit. $\square$

For $r_G^* < r_0 \le r_R^*$ reallocation meets the committee's requirement and gross tightening cannot meet it at any gross limit. A price is defined for a policy only at decisions at which the policy meets the requirement, and we compare prices at the decisions at which both policies do.

### 2.8. *The stress limit and the equivalent penalty*

Suppose that some portfolio in the mandate has stress strictly below the limit. If $\nu \ge 0$ is the multiplier on the constraint $S(x) \le \bar{S}$, the reallocated portfolio minimises $B(x) + \nu S(x)$ on $\mathcal{X}(G)$. Equivalently it minimises

$$(1 - \theta)B(x) + \theta S(x), \qquad \theta = \frac{\nu}{1 + \nu}. \tag{18}$$

At points of differentiability of the value function, $\nu$ measures the marginal increase in fitted variance per unit increase in $\delta$. Elsewhere an optimal multiplier is a subgradient. A positive feasible reduction makes the stress limit bind, since moving from a portfolio strictly inside the limit towards $x_0$ would lower fitted variance. Specifying the limit and recovering its multiplier prices the restriction on the portfolio without assigning a probability to the occurrence of adverse correlations. Section S1 of the supplementary material relates the objective in (18) to mixtures of correlation matrices.

## 3. The bound and the exact worst case

Proposition 1 tests whether the bound is attained at given holdings. A stress limit is set before the portfolio is chosen, however, and the manager needs to know how far $U$ can lie above $W$ at any portfolio that the mandate allows. Theorem 1 answers this with the best possible constant. Theorem 2 then tests whether the portfolio chosen with $U$ in place of $W$ is optimal for the exact problem.

### *3.1. A sharp uniform bound*

Choose $j$ with $w_j = m = \max_i w_i$, and write

$$R = \sum_{i \neq j} w_i, \qquad \Delta = \min_{\epsilon_i \in \{-1,1\}} \left| \sum_{i \neq j} \epsilon_i w_i \right|. \tag{19}$$

Thus $m$ is the largest residual weight and $R$ is the total of the others. The discrepancy $\Delta$ is the smallest difference in total weight between two groups formed from those other assets. Strict balance gives $R > m$.

**Theorem 1** (Sharp residual bound)**.** *For a fixed strictly balanced vector $w$,*

$$\inf_{L(x)>0} \frac{H(x)}{L(x)^2} = \eta_* = \frac{R^2 - m^2}{R^2 - \Delta^2}, \qquad \eta_* L(x)^2 \leq H(x) \leq L(x)^2. \tag{20}$$

*The same infimum holds over fully invested portfolios without further constraints.*

The constant $\eta_*$ is the sharp constant of the Introduction. No larger constant is valid for every portfolio, and the worst-case residual variance of any portfolio lies between $\eta_* L(x)^2$ and $L(x)^2$. The proof in Appendix A compares two convex sets of admissible asset exposures. At an extreme point of the larger set, all but one of the residual exposures are aligned up to sign, and the remaining asset is left to close the position. The worst attainable ratio is consequently determined by the largest residual weight and the best partition of the other weights.

The discrepancy $\Delta$ is the gap of the remaining weights in the sense of Laurent and Poljak (1995), and finding it can require a number-partitioning calculation (Delorme & Poljak, 1993). A simpler coefficient that depends only on the largest residual weight is

$$\eta_0 = 1 - (m/R)^2 \leq \eta_*. \tag{21}$$

For example, a largest share $m/(m + R)$ of 2% gives $1 - \eta_0 = 1/2401$. Section S1 of the supplementary material shows how a single partition of the remaining weights certifies the accuracy of $\eta_0$, treats the case of equal weights and gives the corresponding guarantee for the penalised problem (18). It also shows that $\eta_*$ exceeds $\eta_0$ by a factor of at most 9/8 whenever the remaining weights are themselves balanced, which links the theorem to a classical constant of the maximum-cut problem (Delorme & Poljak, 1993, Corollary 5.1).

### *3.2. A guaranteed reduction in exact stress*

Theorem 1 allows a limit on $U$ to guarantee a stated reduction in $W$. Write $W_-$ for any positive lower bound on $W(x_0)$. One choice is

$$W_- = (c^\top x_0)^2 + \eta_0 L(x_0)^2.$$

Any admissible residual correlation matrix supplies another lower bound by evaluation at $x_0$, and the maximum of such bounds is valid. For any proposed portfolio $x$,

$$1 - \frac{W(x)}{W(x_0)} \;\geq\; 1 - \frac{U(x)}{W_-}. \tag{22}$$

To guarantee a proportional reduction $r_0$ in the exact worst-case variance it therefore suffices to impose $U(x) \leq (1 - r_0)W_-$, provided that this tighter problem is feasible. The lower bound $W_-$ is used because the reduction is measured from $W(x_0)$, which can be smaller than $U(x_0)$.

The limit on $U$ has a simple convex representation. Introduce a free scalar $z$ and variables $v_i$ that satisfy $v_i \geq \pm d_i(x_i - z a_i)$. Then $U(x) \leq \bar{S}$ is equivalent to the existence of such variables with

$$\left\| (c^\top x,\ \mathbf{1}^\top v) \right\|_2 \leq \sqrt{\bar{S}}.$$

Auxiliary variables also allow the gross limit to be expressed by linear inequalities. Reallocation under a limit on $U$ therefore requires only a quadratic objective, linear constraints and one second-order cone.

*Whether a limit can be met.* Theorem 1 also provides a test of whether a stress limit can be met at all. Put $J(x) = (c^\top x)^2 + \eta_0 L(x)^2$. Then $J \leq W \leq U$, and therefore

$$\min_{x \in \mathcal{X}(G)} J(x) \;\leq\; \min_{x \in \mathcal{X}(G)} W(x) \;\leq\; \min_{x \in \mathcal{X}(G)} U(x). \tag{23}$$

A limit on the exact worst-case variance can be met if it is no lower than the minimum of $U$, and it cannot be met if it is lower than the minimum of $J$. Both minima are second-order cone problems, because $J$ has the representation above with $\mathbf{1}^\top v$ multiplied by $\sqrt{\eta_0}$, and neither depends on the limit. Only a limit that lies between the two minima calls for the exact formulation of Section 3.4. Section S1 of the supplementary material derives the least attainable stress under full investment alone and shows that the minimum of $U$ can exceed that of $W$. The same ordering applies to prices whenever the limit can be met under $U$. For a given starting portfolio and a given limit, the price of reallocation under the limit on $W$ then lies between its prices under the same limit on $J$ and on $U$.

### *3.3. Exactness of the solution obtained with the bound*

A portfolio chosen under a limit on $U$ satisfies the same limit on $W$, by (9). It remains to establish when it is also the cheapest portfolio that satisfies the limit on $W$. Let $N_{\mathcal{X}}(x) = \{y : y^\top(x' - x) \leq 0 \text{ for all } x' \in \mathcal{X}(G)\}$ denote the normal cone of the mandate at $x$. For a median $z$ in (7), put $y_z = D(x - za)$. We call a vector $s$ of sign coefficients admissible at $x$ if

$$w^\top s = 0, \qquad |s_i| \leq 1, \qquad s_i = \operatorname{sgn}(x_i - za_i) \text{ if } x_i \neq za_i. \tag{24}$$

The coefficient of an asset that is not tied is its sign relative to the median, and the coefficients of the tied assets are free within $[-1, 1]$. For an admissible $s$ we have $Ds \in \partial L(x)$, and the condition $w^\top s = 0$ is the optimality condition for the multiple of the index that is removed.

**Theorem 2** (Exactness under a portfolio mandate)**.** (a) *Fix $0 < \theta < 1$ and let $\hat{x}$ minimise* (18) *with $S = U$. Suppose $L(\hat{x}) > 0$. The exact and upper-bound minimum values coincide if and only if there exists an $s$ satisfying* (24) *at $\hat{x}$ and both*

$$0 \in (1 - \theta)V\hat{x} + \theta\{cc^\top \hat{x} + L(\hat{x})Ds\} + N_{\mathcal{X}}(\hat{x}), \tag{25}$$

$$2 \max_i w_i \sqrt{1 - s_i^2} \leq \sum_i w_i \sqrt{1 - s_i^2}. \tag{26}$$

*In that case $\hat{x}$ is the unique exact minimiser, and an adverse residual correlation matrix of rank at most three suffices.*

(b) *Let the stress limit $\bar{S}$ satisfy $\min_{x \in \mathcal{X}(G)} W(x) < \bar{S} < W(x_0)$ and $\min_{x \in \mathcal{X}(G)} U(x) \leq \bar{S}$, and let $\hat{x}$ minimise $B$ over $\mathcal{X}(G)$ subject to $U(x) \leq \bar{S}$. Suppose $L(\hat{x}) > 0$. Then $\hat{x}$ also minimises $B$ over $\mathcal{X}(G)$ subject to $W(x) \leq \bar{S}$ if and only if there exist $\theta$ in $(0, 1)$ and $s$ satisfying* (24)*,* (25) *and* (26) *at $\hat{x}$.*

We refer to this result as the optimality condition. Condition (25) is stationarity of the portfolio, and (26) is the polygon condition (3) applied to the lengths $w_i\sqrt{1 - s_i^2}$. Only assets that are tied at the median can have $|s_i| < 1$ and hence a positive length. The test therefore asks whether the tied assets can balance one another in a way that is compatible with the first-order conditions. When they can, the planar polygon supplies a positive semidefinite matrix $\Phi$ of rank at most two, and the adverse matrix is $ss^\top + \Phi$. The proof is in Appendix A, where necessity follows from the first-order condition of the exact problem.

Part (b) is the form that applies to a stress limit. The weight $\theta$ corresponds to a multiplier $\nu = \theta/(1 - \theta)$ of the limit, and the theorem leaves it free. The problem with $U$ can have more than one multiplier at a portfolio at which assets are tied, and the condition need hold for only one of them. Section S1 of the supplementary material gives an example in which the portfolio chosen with the bound is the exact optimum and a single multiplier satisfies the condition.

In the theory of the maximum-cut problem a cost matrix is called exact when the semidefinite optimum is attained at a correlation matrix of rank one (Delorme & Poljak, 1993; Laurent & Poljak, 1995). Our notion is wider. The bound and the worst-case variance can also coincide when no admissible matrix of rank one attains the worst case. Tied assets are then needed to balance the positions held, and an adverse matrix of rank two or three attains it.

*Deciding the test.* The sign coefficients and the multipliers of the mandate in (24) and (25) satisfy linear constraints. The polygon condition is equivalent to requiring, for some $K \in \mathcal{K}$,

$$\begin{pmatrix} K & s \\ s^\top & 1 \end{pmatrix} \succeq 0. \tag{27}$$

The diagonal and the null direction of the Schur complement $K - ss^\top$ imply precisely (26), so that a single semidefinite feasibility problem of order $N + 1$ decides the test for a given $\theta$. In part (b) the multiplier $\nu$ is a further unknown. Dividing (25) by $1 - \theta$ and multiplying (27) by $\nu$ makes every condition linear or semidefinite in $\nu$, $\nu s$ and $\nu K$, so the test remains a single feasibility problem. A cheaper sufficient check uses the multiplier and the sign coefficients returned by the solver of the problem with $U$. Passing this check certifies optimality. A failed check leaves the test undecided, since another multiplier or choice of sign coefficients may pass.

### *3.4. An exact semidefinite formulation*

For modest $N$, or for a target near the maximum in (17), we can work directly with $W$. Let the columns of $Q$ be an orthonormal basis for the orthogonal complement of $w$, and set $u = Q^\top D x$. Since every admissible matrix has the form $K = QZQ^\top$, the primal and dual representations of the residual worst case are

$$\begin{aligned} H(x) &= \max_{Z \succeq 0} \{ u^\top Z u : \ \operatorname{diag}(QZQ^\top) = \mathbf{1} \} \\ &= \min_{y \in \mathbb{R}^N} \left\{ \mathbf{1}^\top y : \ \begin{pmatrix} Q^\top \operatorname{diag}(y) Q & u \\ u^\top & 1 \end{pmatrix} \succeq 0 \right\}. \end{aligned} \tag{28}$$

By the Schur complement the dual inequality is $Q^\top \operatorname{diag}(y) Q \succeq uu^\top$. Removing the compulsory null direction makes the fitted $Q^\top K_0 Q$ positive definite. Taking the entries of $y$ sufficiently large also ensures strict dual feasibility, so both optima are attained and their values coincide.

Since the block constraint in (28) is affine in $(x, y)$, adding $(c^\top x)^2 + \mathbf{1}^\top y \leq \bar{S}$ imposes $W(x) \leq \bar{S}$ exactly. Minimising $B$ subject to this constraint gives the price of reallocation, and minimising the stress expression itself gives $r_R^*$. For gross tightening we impose the same constraint on each affine segment of its path. This locates the first point that meets the stress limit and gives $r_G^*$, and it requires neither a grid of gross limits nor monotonicity of stress along the path.

*Using the two formulations together.* The manager first compares the stress limit with the minima in (23) and then solves the second-order cone problem with $U$ in place of $W$. The solution supplies sign coefficients and multipliers, and (24), (25) and (26) are checked together. A successful check ends the calculation, because the portfolio is then optimal for the exact problem. If the check fails, or if the limit is infeasible for $U$, the manager solves the exact problem through (28). A limit that is expressed as a fraction of $W(x_0)$ also requires one evaluation of $W(x_0)$.

## 4. The price of a small reduction in stress

Proposition 2 orders the costs of the two policies. To determine how far apart they can be for small reductions, we compare their leading terms as the required reduction tends to zero. Throughout this section $S$ may be any finite convex function on $\mathbb{R}^N$. The analysis therefore covers the bound at a portfolio with a tied median and the exact worst case at a portfolio at which several correlation matrices attain it.

### *4.1. Local cost of reallocation*

Write $\mathcal{T} = \mathcal{T}_{\mathcal{X}}(x_0)$ for the tangent cone of $\mathcal{X}(G)$ at $x_0$. For a polyhedron these are precisely the directions $u$ for which $x_0 + tu$ remains feasible for all sufficiently small $t \geq 0$. Put

$$p = 2Vx_0, \quad C = \{u \in \mathcal{T} : p^\top u = 0\}, \qquad S_0'(u) = \lim_{t \downarrow 0} \frac{S(x_0 + tu) - S(x_0)}{t}.$$

Here $p$ is the gradient of fitted variance at the starting portfolio, and $S_0'(u)$ is the rate at which stress changes in the direction $u$. Optimality of $x_0$ implies $p^\top u \geq 0$ on $\mathcal{T}$. The critical cone $C$ contains the changes in holdings that preserve fitted variance to first order. Define

$$\sqrt{M} = \max\{-S_0'(u) : u \in C,\ u^\top V u \leq 1\}. \tag{29}$$

The zero direction is admissible, so $M \geq 0$. A positive value of $M$ means that some change in holdings reduces stress to first order at no first-order cost in fitted variance.

**Theorem 3** (Local cost of reallocation)**.** *Suppose that $V \succ 0$, that the mandate $\mathcal{X}(G)$ is polyhedral, that $S$ is finite and convex on $\mathbb{R}^N$, and that at least one portfolio in $\mathcal{X}(G)$ has lower stress than $x_0$. As $\delta \downarrow 0$ the cost of reallocation satisfies the following alternatives.*

1. *If $M > 0$, then*

$$\pi_R(\delta) = \frac{\delta^2}{M} + o(\delta^2). \tag{30}$$

2. *If $M = 0$, then*

$$\pi_R(\delta) = \alpha\delta + o(\delta), \qquad \alpha = \inf_{\substack{u \in \mathcal{T} \\ S_0'(u) \leq -1}} p^\top u \in (0, \infty). \tag{31}$$

The proof is in Appendix B. In the first case a step along the best critical direction delivers the reduction at a cost equal to the square of its length, and no feasible change of holdings does better to second order. In the second case every direction that reduces stress has a positive first-order cost, and $\alpha$ is the smallest such cost per unit of reduction.

The linear case can arise when the mandate leaves little freedom to adjust the holdings. In the example of Section 5, fixing one additional exposure moves the same portfolio from the quadratic case to the linear case.

### *4.2. The multiplier of the stress limit*

The first derivative of the value of a constraint is familiar from sensitivity analysis. Since that derivative vanishes in the quadratic case, we relate the curvature in Theorem 3 to the multiplier on the stress limit once a positive reduction has been imposed.

**Proposition 3** (Multipliers of the stress limit)**.** *Under the hypotheses of Theorem 3, define*

$$\bar{\nu} = \max\{\nu \geq 0 : -(p + \nu\psi) \in N_{\mathcal{X}}(x_0) \text{ \textit{for some} } \psi \in \partial S(x_0)\}.$$

*Then $\bar{\nu} = \pi_R'(0+)$ is finite. It is zero exactly when $M > 0$, and it equals $\alpha$ when $M = 0$. In the quadratic case every optimal multiplier $\nu(\delta)$ for a sufficiently small positive reduction satisfies*

$$\nu(\delta) = 2\delta/M + o(\delta), \qquad \pi_R(\delta) = \tfrac{1}{2}\nu(\delta)\delta + o(\delta^2). \tag{32}$$

Zero is always a multiplier at the starting portfolio. The two cases in Theorem 3 differ in whether a positive multiplier is also possible there. In the quadratic case the local prediction for a proportional reduction $r_0$ is $\theta = 2r_0 S(x_0)/M + o(r_0)$, and its leading term can be computed from the starting portfolio. The proof of the proposition is in Appendix B.

### *4.3. The cost of following a prescribed path*

The mandate may prescribe how the reduction is to be achieved. Suppose the prescribed path is feasible and has the form $x_0 + tu$ for all sufficiently small $t \geq 0$. A move towards an admissible index, with $u = a - x_0$, and the first moving segment of gross tightening both have this form. Write

$$\mu = p^\top u, \qquad \chi = -S_0'(u).$$

Here $\mu$ is the marginal fitted cost and $\chi$ is the marginal reduction in stress per unit of movement along the path. Denote by $\pi_u(\delta)$ the fitted cost at the first point at which the path delivers the reduction.

**Proposition 4** (A prescribed direction)**.** *Suppose $\chi > 0$. If $\mu > 0$, then $\pi_u(\delta) = (\mu/\chi)\delta + o(\delta)$. If $\mu = 0$, then $M > 0$ and*

$$\pi_u(\delta) = \frac{u^\top V u}{\chi^2}\delta^2 + o(\delta^2), \qquad \frac{\pi_u(\delta)}{\pi_R(\delta)} \longrightarrow \frac{M u^\top V u}{\chi^2} \geq 1. \tag{33}$$

*Equality in the limiting ratio holds exactly when $u/\sqrt{u^\top V u}$ attains* (29).

*Proof.* The decrease in stress at $t$ is $\chi t + o(t)$. Bracketing the first crossing by $(1 \pm \epsilon)\delta/\chi$ gives $t_\delta = \delta/\chi + o(\delta)$. The cost is exactly $\mu t + t^2 u^\top V u$. If $\mu = 0$, then $u \in C$ and $\chi > 0$ gives $0 < \chi \leq \sqrt{M u^\top V u}$ by (29). Theorem 3 gives the ratio and the equality condition. □

The path of gross tightening solves a strictly convex quadratic programme with polyhedral constraints and an affine right-hand side, and it is therefore piecewise affine. Measuring $t$ from the gross exposure in use, $\|x_0\|_1$, and taking $u_G$ in the direction of a lower gross limit, we have $\pi_u = \pi_G$ with $\mu$ equal to the shadow price of the gross limit.

The two regimes of the gross limit now separate. Suppose first that the limit binds at $x_0$ with $\mu, \chi > 0$. When $M > 0$, the ratio $\pi_G/\pi_R$ grows like $\mu M/(\chi\delta)$ as the reduction becomes small, while the difference of the two prices is $(\mu/\chi)\delta + o(\delta)$. When $M = 0$, the ratio tends to $\mu/(\alpha\chi)$.

Suppose instead that the gross limit is slack at $x_0$. The holdings then remain unchanged until the limit has been lowered to the gross exposure in use. In the absence of other restrictions, the starting portfolio minimises $B$ under the sole constraint of full investment. Consequently $p$ is proportional to $\mathbf{1}$ and $\mu = 0$ on the first moving segment, so that (33) applies whenever $\chi > 0$. Both prices are then quadratic in the reduction, and their ratio tends to the constant $M u_G^\top V u_G/\chi^2 \geq 1$. Additional restrictions require a check on $p^\top u_G$ at that point. If $\chi \leq 0$, convexity precludes a reduction on the first segment, although stress may fall on a later one.

### *4.4. Computing the coefficients*

When $C$ is a nonzero subspace with basis matrix $Q$ and $S$ is differentiable at $x_0$, let $\psi = \nabla S(x_0)$. Projection in the inner product defined by $V$ yields

$$M = \psi^\top Q (Q^\top V Q)^{-1} Q^\top \psi. \tag{34}$$

For $S = U$ the gradient is $\psi = 2cc^\top x_0 + 2L(x_0)Ds$ with $s$ satisfying (24). For $S = W$ a matrix $K_*$ that attains the residual worst case at $x_0$ supplies $\psi = 2cc^\top x_0 + 2DK_*Dx_0$. Section S2 of the supplementary material treats a general cone and a point at which $S$ is not differentiable. It also gives closed forms for $\mu$ and for the direction of gross tightening when the gross limit binds.

## 5. An example with fixed signal exposure

Reducing exposure to a trading signal may lower measured risk at the expense of the strategy that the portfolio was designed to implement. In this example both policies must preserve the same signal exposure. We choose residual weights for which $W = U$, so that the bound plays no part in the comparison of prices.

Take four stocks, $a = \mathbf{1}/4$, $D = I$, index variance 9 and

$$b = (0.5, 0.5, 0.75, 2.25)^\top, \qquad K_0 = \tfrac{4}{3}(I - \mathbf{1}\mathbf{1}^\top/4), \qquad V = 9bb^\top + K_0.$$

Since $a^\top b = 1$ and $K_0\mathbf{1} = 0$, the fitted covariance is compatible with the index. Equal residual weights and an even number of assets imply $W = U$ at every portfolio, by Theorem 1. The mandate requires full investment, a gross limit of 1.50 and exposure $x_1 - x_2 = 0.70$ to the signal $(1, -1, 0, 0)^\top$. The index does not satisfy the signal restriction, so the route of Section 2.6 is not available here. Let $t = x_1 + x_2$ and $g = 1 - 2x_4$, so that $g$ is gross exposure whenever the first three positions are long and the fourth is short. Every portfolio satisfying the two equalities can be written as

$$x = \tfrac{1}{2}(t + 0.7,\ t - 0.7,\ 1 + g - 2t,\ 1 - g)^\top.$$

At the solutions in Table 1, $x_1 > x_3 > x_2 > x_4$, whence $L = x_1 + x_3 - x_2 - x_4 = g - t + 0.7$. With $\beta = b^\top x = 1.5 - 0.75g - 0.25t$, the fitted variance and the worst-case variance are

$$B = 9\beta^2 + \tfrac{4}{3}(x^\top x - 1/4), \qquad W = 9\beta^2 + (g - t + 0.7)^2.$$

For fixed $g$, unconstrained minimisation of $B$ gives

$$t_0(g) = \frac{4.5(1.5 - 0.75g) + \tfrac{4}{3}(1 + g)}{5.125}.$$

At $g = 1.50$ the fitted variance is 0.966233 and the worst-case variance is 1.641484, so that a reduction of 1% sets the stress limit at 1.625069.

Table 1: Holdings, gross exposure and fitted cost in the four-stock example with fixed signal exposure

| Portfolio | $x_1$ | $x_2$ | $x_3$ | $x_4$ | Gross | Cost (%) |
| --- | ---: | ---: | ---: | ---: | ---: | ---: |
| Starting portfolio | 0.83984 | 0.13984 | 0.27033 | −0.25000 | 1.50000 | 0 |
| Reallocation | 0.84256 | 0.14256 | 0.26489 | −0.25000 | 1.50000 | 0.00785 |
| Gross tightening | 0.84162 | 0.14162 | 0.26230 | −0.24554 | 1.49107 | 1.02550 |

Cost is the percentage increase in $B$ over the starting portfolio. Both constrained portfolios attain the same $W$ and satisfy the signal restriction exactly before rounding.

Reallocation leaves the short position intact. It sells part of stock 3 and divides the proceeds equally between stocks 1 and 2, which preserves both the signal exposure and gross exposure.

Gross tightening buys back part of the short position in stock 4, which has the highest beta. The loss of that hedge accounts for the much larger increase in fitted variance. The price of the same protection is 0.00785% of fitted variance under reallocation and 1.02550% under gross tightening, a ratio of about 130.

Both solutions satisfy the first-order conditions of the full convex programmes, with positive multipliers on the active inequalities. Substituting $M = 3.5734$, $\mu = 1.0623$ and $\chi = 1.8900$ into the local formulas of Section 4 predicts prices of 0.00780% and 0.955% of the starting fitted variance for a reduction of 1%, compared with 0.00785% and 1.02550% in Table 1. The computed multiplier of the stress limit is 0.00927, and the prediction $2\delta/M$ is 0.00919.

Along the path of gross tightening the largest attainable reduction is 8.73%, at a cost of 20.86% in fitted variance. Reallocation achieves the same reduction at a cost of 0.63% and can reach 15.32%. Section S3 of the supplementary material derives these limits and illustrates the two adjustment paths.

*An additional constraint.* Suppose the mandate also fixes $x_1 + x_2 = t_0(1.50)$ while retaining $x_1 - x_2 = 0.70$. The starting portfolio remains feasible, but the only local adjustment left is an exchange between stocks 3 and 4. Holding $t$ fixed, the derivatives at the starting portfolio are

$$B_g = -13.5\beta + \tfrac{4}{3}(x_3 - x_4) = -1.06233, \qquad W_g = -13.5\beta + 2(g - t + 0.7) = 0.68455.$$

A reduction in $g$ lowers stress and immediately raises fitted variance. Since the critical cone contains only zero, $M = 0$ and both policies follow the same local path at a cost of $1.55186\,\delta + o(\delta)$ in units of variance. By Proposition 3, the largest multiplier of the stress limit at the starting portfolio has risen from zero to 1.55186. The covariance matrix, the starting holdings and the stress measure are unchanged, so the loss of the cost advantage is attributable to the additional restriction.

## 6. An equity mandate with two groups of stocks

We now apply the results in a setting in which the concern of the risk committee is well founded. The fund holds stocks that fall into two groups, and the stocks in each group tend to move together even after the index has been allowed for. The risk model against which the fund is measured is a single-index model, which takes no account of the groups. The committee sets a limit on worst-case variance, and we establish which policies can meet the limit, what the limit costs and what happened to the risk that was subsequently realised.

### *6.1. Design*

The data are daily total returns on the historical constituents of the S&P 500 from 22 December 2000 to 22 December 2025. A decision is taken every 22 trading sessions from 23 December 2002 to 19 November 2025, which gives 263 decisions. At each decision we select two groups of ten stocks from the constituents of the index at that date, using the previous 500 daily returns. For every stock we find the nine other stocks whose residual returns are most highly correlated with its own, and the first group consists of the stock for which these nine correlations are highest on average together with its nine peers. The second group is found in the same way among the stocks that have low average residual correlation with the first group. The rule uses no industry classification, and it concentrates residual dependence within the two groups by construction. Section S4 of the supplementary material specifies it in full.

For the twenty selected stocks we use the latest 120 daily returns and their own equally weighted index, so that $a = \mathbf{1}/20$. The reference model retains the fitted betas and residual volatilities and replaces the residual correlation matrix by the matrix that is closest to the identity among those compatible with the index identity. It is the single-index model adjusted for that identity, and it omits the dependence within the groups. The mandate requires full investment and allows gross exposure of up to 150%, and $x_0$ is the portfolio with the lowest fitted variance under the reference model.

The committee requires the exact worst-case variance to be halved, so that the stress limit at each decision is $\bar{W} = W(x_0)/2$. We also report reductions of 10%, 30% and 70%, and halving is the largest of the four requirements that reallocation can meet at most decisions. The limit at a given decision is the same for every policy. We compare reallocation, gross tightening and the move towards the index of Section 2.6, which here is a move towards equal weights. The price of a policy in per cent is $100[B(x)/B(x_0) - 1]$.

### *6.2. What each policy can deliver*

Figure 1 shows the number of decisions at which each policy meets the required reduction. For a reduction of 10% all three succeed at 255 or more of the 263 decisions. The policies separate as the requirement becomes more demanding. Reallocation halves the worst-case variance at 209 decisions, the move towards the index at 159 and gross tightening at 18. A reduction of 70% is delivered by reallocation at 56 decisions and by gross tightening at none.

Allowing the manager to choose between the two simpler routes does not close the gap. At the 50% requirement both routes succeed at 15 decisions, only the move towards the index at 144 and only gross tightening at 3, so that at least one of them succeeds at 162 decisions. Reallocation delivers the requirement at a further 47 decisions at which neither of them can.

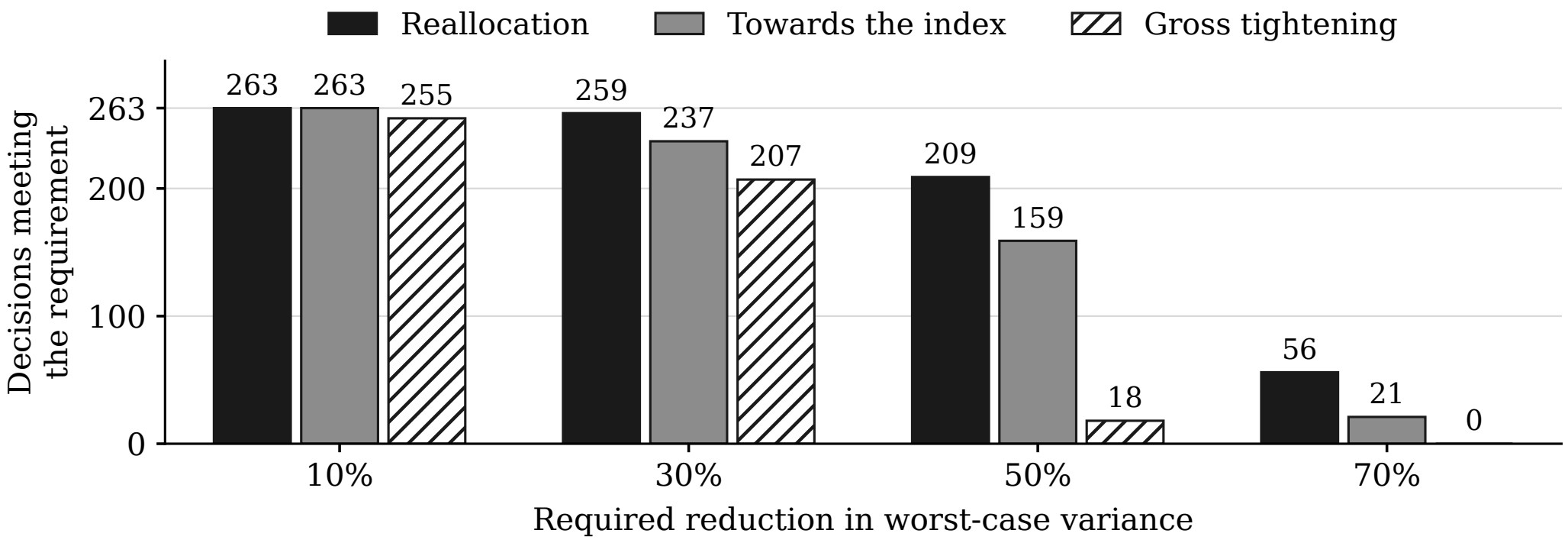

Figure 1: Number of decisions, out of 263, at which each policy meets the required reduction in exact worst-case variance. All policies start from the same portfolio and face the same stress limit at each decision.

### *6.3. What the protection costs*

Table 2 compares prices at the 50% requirement on the decisions at which the policies being compared both succeed. Reallocation costs less than the alternative at every one of the 162 decisions at which an alternative exists. Measured against the cheaper of the two alternatives at each decision, the median saving is 27.20% of the alternative price. The median difference between the two prices is 9.44 percentage points of fitted variance, and the smallest difference at any decision is 0.51 percentage points.

Table 2: Median prices of a 50% reduction in exact worst-case variance

| | | Price (% of fitted variance) | | Saving |
| --- | ---: | ---: | ---: | ---: |
| Alternative policy | Decisions | Reallocation | Alternative | (%) |
| Move towards the index | 159 | 27.46 | 41.27 | 30.96 |
| Gross tightening | 18 | 25.40 | 39.34 | 26.51 |
| Cheaper of the two | 162 | 28.20 | 41.31 | 27.20 |
| All decisions at which reallocation succeeds | 209 | 43.29 | | |

Each row uses the decisions at which reallocation and the alternative both meet the stress limit. Prices are medians of $100[B(x)/B(x_0) - 1]$. The saving is $100(1 - \pi_R/\pi)$ for the alternative price $\pi$, calculated at each decision before the median is taken.

Reallocation does not obtain the reduction by lowering the exposure of the portfolio to the index. At every one of the 209 decisions the index term $(c^\top x)^2$ of the worst-case variance is higher after reallocation than before, and the median beta of the portfolio rises from 0.34 to 0.51. The whole reduction therefore comes from the worst-case residual variance $H$, which falls by 62% at the median decision and by at least 53% at every decision.

### *6.4. Accuracy of the bound and optimality of the solution*

The sharp constant of Theorem 1 has a median of 0.9937 over the 263 decisions and is never below 0.9639. The bound is closer to the worst-case variance than this guarantee requires. Proposition 1 identifies 96 starting portfolios at which $U$ and $W$ coincide. Over all starting portfolios the median excess of $U$ over $W$ is 0.029% and the largest is 0.83%.

Once the stress limits have been set, the two bounds decide whether each requirement can be met. For each of the four requirements and each of the 263 decisions, the minimum of $U$ in (23) lies within the stress limit whenever the requirement can be met, and the minimum of $J$ lies above the limit whenever it cannot. The two minima therefore settle all 1,052 comparisons, and none of them calls for the exact formulation.

At the 50% requirement we solve the second-order cone problem with $U$ and apply the optimality condition of Theorem 2. The condition holds at all 209 decisions at which the requirement can be met. The portfolio obtained with the bound is therefore the exact optimum at every one of them, and the price found in this way differs from the price found by solving the semidefinite programme separately by less than 0.00003 percentage points. Between 3 and 18 stocks are tied at the weighted median, with a median of 9, and their free sign coefficients allow the residual vectors to balance while stationarity is satisfied. The condition also holds at all 209 decisions when the fitted model is replaced by either of the two alternative models introduced below.

### *6.5. Small reductions*

To examine the leading terms of the two prices we impose two small reductions in the exact worst-case variance. Let $r_0 = \delta/W(x_0)$ be the proportional reduction. The gross limit binds with a positive shadow price at 183 decisions. By Proposition 4 the ratio of the price of gross tightening to the price of reallocation is then predicted to be $\kappa/r_0$ with $\kappa = \mu M/[\chi W(x_0)]$, and the median of $\kappa$ is 0.0937. At the other 80 decisions the gross limit is slack, and the predicted ratio is the constant in (33), which has a median of 2.240.

Table 3 shows that the predictions agree with the prices obtained by solving both problems. With the gross limit binding, a reduction of one tenth of one per cent costs about 94 times as much through gross tightening as through reallocation. The linear and quadratic terms of the theory are visible in the prices themselves. When the required reduction falls from 0.10% to 0.03%, the price of gross tightening falls to about three tenths of its former value and the price of reallocation to about nine hundredths. This is the difference between the linear term of Proposition 4 and the quadratic term of Theorem 3. With the gross limit slack, both prices fall to about nine hundredths, as the theory predicts for two quadratic prices.

Table 3: Prices of small reductions in exact worst-case variance and the accuracy of the predicted price ratios

| | | Price (% of fitted variance) | | Ratio $\pi_G/\pi_R$ | | Error |
|---|---|---|---|---|---|---|
| Gross limit | Reduction | Reallocation | Tightening | Predicted | Solved | (%) |
| Binding | 0.10% | 0.0003491 | 0.032185 | 93.745 | 93.796 | 0.156 |
| | 0.03% | 0.0000317 | 0.009643 | 312.483 | 312.533 | 0.043 |
| Slack | 0.10% | 0.0000935 | 0.000222 | 2.240 | 2.234 | 0.033 |
| | 0.03% | 0.0000084 | 0.000020 | 2.240 | 2.236 | 0.009 |

Each entry is a median over the 183 decisions at which the gross limit binds or the 80 at which it is slack. Ratios and errors are calculated at each decision before the median is taken. The error is the absolute difference between the predicted and solved ratios as a percentage of the solved ratio.

### *6.6. Realised risk and the choice of fitted model*

We measure realised risk by the sample variance of the daily returns on each portfolio over the 22 sessions that follow the decision, with the weights held fixed. Complete returns are available after 257 decisions, and the 50% requirement can be met at 205 of them. Table 4 reports the results for these 205 decisions.

At these decisions the starting portfolios of the reference model had a fitted volatility of 11.5% a year, a worst-case volatility of 28.4% and a realised volatility of 28.4%, each calculated from the mean variance over the decisions. Realised variance exceeded fitted variance at 197 of the 205 decisions. The median ratio of realised to fitted volatility was 2.3, and the median ratio of realised to worst-case volatility was 0.79. Reallocation to the stress limit reduced realised volatility to 23.6%, which is a reduction of 30.64% in realised variance. Realised variance was lower at 192 of the 205 decisions, and the median reduction across decisions was 36.5%. If the starting portfolio is retained at the decisions at which the requirement cannot be met, realised variance is 24.70% lower over all 257 decisions. The reduction in realised variance also increases with the protection required. It is 5.6%, 16.7%, 30.6% and 39.0% for required reductions of 10%, 30%, 50% and 70% in worst-case variance, each on the decisions at which that requirement can be met, and 6.7%, 19.8%, 31.9% and 39.0% on the 56 decisions at which all four can be met. At the decisions at which the move towards the index also meets the 50% requirement, the two policies reduce realised variance by 32.5% and 31.7%, and reallocation does so at about two thirds of the price.

The worst-case variance of a given portfolio does not depend on the fitted residual correlations, because it is defined by quantities that every admissible covariance matrix shares. The limit that the committee has set therefore applies unchanged to a manager who has discretion over the model and estimates the residual correlations. The second and third rows of Table 4 keep $a$, $c$, $D$

Table 4: Price and realised risk under one stress limit and three fitted models, 205 decisions

| | Median | Realised volatility (%) | | Change in realised | |
| --- | --- | --- | --- | --- | --- |
| Fitted model | price (%) | Before | At the limit | variance (%), | 95% interval |
| Reference (full shrinkage) | 42.97 | 28.39 | 23.64 | −30.64 | [−36.11, −27.30] |
| Estimated shrinkage | 9.66 | 20.67 | 21.32 | 6.36 | [−0.75, 12.45] |
| Sample covariance | 10.73 | 20.70 | 21.37 | 6.63 | [−0.11, 12.59] |

Every row uses the same stress limit $W(x_0)/2$ at each decision, where $x_0$ is the starting portfolio of the reference model. Before and at the limit refer to the minimum-variance portfolio of each fitted model without and with the stress limit. Volatility is the annualised square root of the mean realised variance. Intervals are obtained by resampling blocks of 24 consecutive decisions (Politis & Romano, 1992). The median price of the reference model is 42.97% on these 205 decisions and 43.29% on the 209 decisions of Table 2.

and $\bar{W}$ unchanged and replace the fitted residual correlation matrix by a shrinkage estimate with estimated intensity and by the sample estimate. Their unconstrained portfolios exceed the limit at every one of the 205 decisions, by median factors of 2.28 and 2.32. Meeting the limit costs about 10% of fitted variance under either model, compared with 43% under the reference model, where each price is measured against the model's own starting portfolio. Realised volatility at the limit is close to its level without the limit. Among the portfolios that comply with the limit, those of the estimated-shrinkage model have realised variance 18.69% lower than those of the reference model, with a 95% interval from 6.96% to 25.66%. The committee can therefore fix the protection that it requires and leave the manager free to use a better estimate of dependence, which lowers both the price of the protection and the risk that is realised.

Section S5 of the supplementary material reports the same experiment for two further baskets of stocks that have no member in common with the first at any decision, for gross limits from 125% to 200% and for estimation windows of 60 and 30 sessions. In every case reallocation halves the worst-case variance at most decisions, and under the reference model realised variance falls by between 20% and 34%.

## 7. Conclusion

A risk committee that doubts the correlations on which a low-variance portfolio depends needs to know what protection is available and what it costs. We have measured protection by the reduction in the worst-case variance over all residual correlations that are consistent with the individual variances and with the covariances of the assets with an internal index. We have measured its price by the fitted variance that the manager gives up. Both can be calculated before any trade is made.

Three results concern the worst-case variance itself, which is defined by an optimisation over correlation matrices and not by a formula. A bound that is computed from a weighted median never understates it. A sharp constant, which depends only on how residual weight is spread across the assets, states how far the bound can lie above it. An optimality condition establishes when the portfolio chosen with the bound is the exact optimum, and an adverse correlation matrix of rank at most three then suffices. To our knowledge these results are new. They extend the study of correlation matrices with a prescribed null vector from the question of their existence to the optimisation of a portfolio over them.

Reallocation delivers every reduction that a tighter gross limit or a move towards the index can deliver, at a price that is never higher, and it delivers reductions that are beyond the reach of either. For a small reduction its price grows with the square of the reduction whenever some change of holdings lowers stress at no first-order cost, whereas the price of gross tightening grows in proportion to the reduction when the gross limit binds with a positive shadow price and stress falls as the limit is tightened. In the equity application reallocation halved the worst-case variance at four decisions in five, where gross tightening succeeded at fewer than one in ten, and wherever an alternative was available reallocation cost less. Wherever the worst-case variance could be halved, the portfolio chosen with the bound was the exact optimum. The protected portfolios went on to have realised variance about 30% lower. Compared with the reference model under the same limit, a better estimate of dependence lowered both the price of the limit and the risk that was realised.

For a risk committee the conclusion is direct. The committee decides which features of the covariance estimate it is prepared to rely on and states the protection that it requires as a limit on worst-case variance. The manager can then establish, before trading, whether the limit can be met and what it costs, and can meet it by the cheapest change of holdings that the mandate allows. A limit on gross exposure is never a cheaper route to the same protection, and often it cannot deliver that protection at all.

## Appendix A. Proofs for Sections 2 and 3

### *A.1. Proof of Proposition 1*

*Proof.* The left and right derivatives of the objective in (7) bracket zero precisely when $I_z \leq w_Z$. For $L > 0$, attaining the upper bound requires equality in the vector triangle inequality. All non-tied unit vectors must therefore coincide up to the signs of $x_i - za_i$. Their weighted resultant has length $I_z$. The tied vectors contribute nothing to portfolio residual risk and can cancel this resultant exactly over the interval in (10). Rotating a closing configuration into position proves sufficiency. If $L = 0$, all indices are tied and Lemma 1 applies. Finally, attaining $A_d^2$ requires $L = A_d$, which is equivalent to zero being a median. Apply the test at $z = 0$. $\square$

### *A.2. Proof of Theorem 1*

*Two support functions.* Let $y = Dx$ and introduce the compact convex sets

$$\mathcal{A} = \{s \in [-1, 1]^N : w^\top s = 0\}, \qquad \mathcal{E} = \{s : \text{some } K \in \mathcal{K} \text{ satisfies } K \succeq ss^\top\}.$$

Convexity and compactness of $\mathcal{E}$ follow by projecting the compact set of pairs $(s, K)$ for which the block matrix with diagonal blocks $K$ and $1$ and off-diagonal block $s$ is positive semidefinite. The support functions in direction $y$ satisfy

$$L(x) = \max_{s \in \mathcal{A}} s^\top y, \qquad \sqrt{H(x)} = \max_{s \in \mathcal{E}} s^\top y. \tag{A.1}$$

The first equality is the dual of the absolute deviation minimisation in (7). Equivalently, assign the signs of $y_i - zw_i$ away from the median and balance the remaining signs in $[-1, 1]$. For the second, $K \succeq ss^\top$ implies $(s^\top y)^2 \leq y^\top K y$. If $y^\top K y > 0$, equality follows by choosing $s = Ky/\sqrt{y^\top K y}$. The case of zero maximum follows by taking $s = 0$.

In particular, $\mathcal{E} \subseteq \mathcal{A}$. A vector $s \in \mathcal{A}$ lies in $\mathcal{E}$ precisely when the lengths $w_i\sqrt{1 - s_i^2}$ satisfy (3). This is the necessary and sufficient Gram condition on $K - ss^\top$ with diagonal $1 - s_i^2$ and null vector $w$. Thus the largest $\rho$ for which $\rho\mathcal{A} \subseteq \mathcal{E}$ has square equal to the infimum in Theorem 1, by separation of convex sets. Every direction $y$ is available since $D$ is invertible. Translating $x$ by a multiple of $a$ leaves both support functions unchanged and can enforce full investment.

*The extremal vertex.* It suffices to test vertices of $\mathcal{A}$. If two coordinates were strictly inside $[-1, 1]$, they could be perturbed in opposite weighted directions, so at a vertex at most one coordinate is free. Designate it by $k$, choosing any $k$ if all coordinates are signs. Set

$$R_k = \sum_{i \neq k} w_i, \qquad F_k = \sum_{i \neq k} \epsilon_i w_i, \qquad s_k = -F_k/w_k, \qquad |F_k| \leq w_k.$$

At $\rho s$ the polygon lengths are $w_i\sqrt{1 - \rho^2}$ for $i \neq k$ and $\sqrt{w_k^2 - \rho^2 F_k^2}$ for $k$. Compared with uniform scaling of the original balanced lengths, only side $k$ can be longer. Hence it is the only side that can violate the polygon condition. Squaring its inequality gives

$$\rho^2 \leq \frac{R_k^2 - w_k^2}{R_k^2 - F_k^2}. \tag{A.2}$$

When $k \neq j$, giving asset $k$ the sign previously assigned to asset $j$ shows that $\Delta \leq |F_k| + m - w_k$. For $k = j$ the same inequality follows by definition. Since $|F_k| \leq w_k \leq m$,

$$m^2 - \Delta^2 \ \geq \ w_k^2 - F_k^2 + 2(m - w_k)(w_k - |F_k|) \ \geq \ w_k^2 - F_k^2.$$

Also $R^2 - m^2 \leq R_k^2 - w_k^2$, since $R_k + w_k = R + m$. Taking reciprocals of the right side of (A.2) gives

$$1 + \frac{w_k^2 - F_k^2}{R_k^2 - w_k^2} \leq 1 + \frac{m^2 - \Delta^2}{R^2 - m^2}.$$

Balancing the signs successively by assigning each next weight to the lighter side keeps the discrepancy at most $m$. Hence $\Delta \leq m$ and the vertex with $k = j$ and $|F_j| = \Delta$ exists. It attains the smallest bound in (A.2). The support identities give the inequality and its sharpness. □

### *A.3. Proof of Theorem 2*

*Proof of part (a).* If (26) holds, the lengths $w_i\sqrt{1 - s_i^2}$ close in a plane, and the Gram matrix of the corresponding planar vectors of lengths $\sqrt{1 - s_i^2}$ is a positive semidefinite matrix $\Phi$ of rank at most two with diagonal $1 - s_i^2$ and $\Phi w = 0$. This is the rank-two construction of Laurent and Poljak (1996, Lemma 5.3) after a rescaling of the coordinates. Every row with $|s_i| = 1$ vanishes, so $\Phi y_z = 0$. Consequently $K_* = ss^\top + \Phi$ is admissible and $K_* D\hat{x} = L(\hat{x})s$. This matrix attains $U(\hat{x})$ in the exact problem. By (25), $\hat{x}$ minimises the quadratic objective for that particular adverse matrix over the mandate. The two optimal values coincide. Strict convexity follows from the positive coefficient on $V$.

Conversely, equality of optimal values forces $W(\hat{x}) = U(\hat{x})$ and makes $\hat{x}$ optimal for the exact criterion. The subdifferential of a maximum of smooth convex quadratics indexed by a compact set is the convex hull of the active gradients. The active matrices here form a convex face and the gradient is affine in $K$. Hence a single active $K_*$ supplies stationarity. Put $s = K_* D\hat{x}/L(\hat{x})$. Cauchy–Schwarz gives $K_* \succeq ss^\top$. Thus $|s_i| \leq 1$, $w^\top s = 0$ and $s^\top y_z = L(\hat{x})$, implying (24). The Gram representation of $K_* - ss^\top$ gives (26). □

*Proof of part (b).* A portfolio that solves either constrained problem differs from $x_0$, because $U(x_0) \geq W(x_0) > \bar{S}$. It also meets its limit with equality. If the limit were slack, a small step towards $x_0$ would preserve the limit, remain in $\mathcal{X}(G)$ and lower $B$, since $B$ is strictly convex and $x_0$ minimises it over $\mathcal{X}(G)$. In particular $U(\hat{x}) = \bar{S}$.

Suppose that some $\theta$ in $(0, 1)$ and some $s$ satisfy (24), (25) and (26) at $\hat{x}$. For an admissible $s$ the vector $cc^\top \hat{x} + L(\hat{x})Ds$ is half a subgradient of $U$ at $\hat{x}$, so that (25) is the first-order condition for $\hat{x}$ to minimise the convex function $(1 - \theta)B + \theta U$ over $\mathcal{X}(G)$. Part (a) applies. It shows that $\hat{x}$ minimises $(1 - \theta)B + \theta W$ over $\mathcal{X}(G)$ with the same minimum value, which gives $W(\hat{x}) = U(\hat{x}) = \bar{S}$. Every $x \in \mathcal{X}(G)$ with $W(x) \leq \bar{S}$ therefore satisfies

$$(1 - \theta)B(x) \;\geq\; (1 - \theta)B(\hat{x}) + \theta\{W(\hat{x}) - W(x)\} \;\geq\; (1 - \theta)B(\hat{x}),$$

and $\hat{x}$ solves the problem with $W$.

Conversely, suppose that $\hat{x}$ solves the problem with $W$. Then $W(\hat{x}) = \bar{S}$ by the first paragraph. The problem with $W$ is convex, its other constraints are linear and some portfolio in $\mathcal{X}(G)$ has $W < \bar{S}$. There is therefore a multiplier $\nu \geq 0$ such that $\hat{x}$ minimises $B + \nu W$ over $\mathcal{X}(G)$ (Boyd & Vandenberghe, 2004, Sections 5.2.3 and 5.5.2), and $\nu > 0$ because $\hat{x} \neq x_0$. Put $\theta = \nu/(1 + \nu)$, so that $\hat{x}$ minimises $(1 - \theta)B + \theta W$ over $\mathcal{X}(G)$. Since $U \geq W$ everywhere and $U(\hat{x}) = W(\hat{x})$,

$$\min_{x \in \mathcal{X}(G)} \{(1-\theta)B + \theta U\} \geq \min_{x \in \mathcal{X}(G)} \{(1-\theta)B + \theta W\} = (1-\theta)B(\hat{x}) + \theta U(\hat{x}) \geq \min_{x \in \mathcal{X}(G)} \{(1-\theta)B + \theta U\}.$$

Hence $\hat{x}$ minimises (18) with $S = U$, and the exact and upper-bound minimum values coincide. Part (a) supplies the sign coefficients. □

# Appendix B. Proofs for Section 4

## *B.1. Proof of Theorem 3*

*Proof.* For any feasible displacement $v$ the exact expansion is

$$B(x_0 + v) - B(x_0) = p^\top v + v^\top V v, \qquad p^\top v \geq 0. \tag{B.1}$$

Suppose $M > 0$. A maximiser in (29) exists by compactness and has unit $V$-norm. For any fixed $\epsilon > 0$, a step of length $(1 + \epsilon)\delta/\sqrt{M}$ along it delivers the reduction for small enough $\delta$. Its cost is the squared step. Letting $\epsilon$ decrease proves the upper bound.

For the reverse bound, let $v_\delta$ be an optimal displacement. The upper bound, (B.1) and positive definiteness imply $\|v_\delta\|_2 = O(\delta)$ and $p^\top v_\delta = O(\delta^2)$. Along any subsequence for which $v_\delta/\delta \to u$, we have $u \in C$. Local Lipschitz continuity of a finite convex function gives $S_0'(u) \leq -1$ by replacing $v_\delta$ by $\delta u$ in the stress constraint. Hence $u^\top V u \geq 1/M$. Dropping the nonnegative linear term from (B.1) proves (30).

For the second case, convexity gives $S_0'(v_\delta) \leq -\delta$. Thus the cost is at least $\alpha\delta$. A portfolio of lower stress supplies a direction with strictly negative derivative, so $\alpha$ is finite. For any admissible $u$ in (31), a step $(1 + \epsilon)\delta u$ is feasible for small $\delta$. Taking the infimum and letting $\epsilon$ decrease gives the upper bound.

It remains to prove strict positivity. The polyhedral cone $\mathcal{T}$ has finitely many generators, including opposite generators for its lineality space. Split a conic representation of $u$ into $u_0 + u_+$, grouping the generators of zero and positive $p$-cost. Then $u_0 \in C$ and $\|u_+\|_2 \leq \Gamma p^\top u$ for a finite constant $\Gamma$, by taking the largest norm-to-cost ratio among positive-cost generators. If there are no such generators, a feasible decrease would force $M > 0$. The derivative $S_0'$ is the support function of the compact subdifferential $\partial S(x_0)$ and hence Lipschitz with some constant $\Lambda$. When $M = 0$, $S_0'(u_0) \geq 0$, so $S_0'(u) \geq -\Lambda\Gamma p^\top u$. This proves $\alpha > 0$. □

### *B.2. Proof of Proposition 3*

*Proof.* Extend $\pi_R$ by zero for negative reductions and by $+\infty$ for infeasible reductions. The epigraph is convex by mixing feasible portfolios. A strictly lower stress is attainable, so zero is interior to the domain. A nonnegative $\nu$ in the displayed set makes $x_0$ minimise $B + \nu S$ over the mandate, giving $\pi_R(d) \geq \nu d$ for every reduction $d$. Conversely, if $\nu$ supports $\pi_R$ at zero, it is nonnegative. For any feasible $x$ take $d = S(x_0) - S(x)$. Then

$$B(x) - B(x_0) \geq \pi_R(d) \geq \nu\{S(x_0) - S(x)\}.$$

This recovers the same minimisation and hence stationarity. The largest supporting slope is the finite right derivative. Theorem 3 identifies its value.

At a positive reduction each multiplier is a supporting slope. Bound it between the secant slopes to the left and right at distances $\epsilon\delta$, with $0 < \epsilon < 1$. By (30) these are $(2 - \epsilon)\delta/M + o(\delta)$ and $(2 + \epsilon)\delta/M + o(\delta)$. Let $\delta$ tend to zero and then $\epsilon$ tend to zero. Substitution proves the second identity. $\square$

## Funding

This research did not receive any specific grant from funding agencies in the public, commercial, or not-for-profit sectors.

## References

Barrett, W., & Pierce, S. (2003). Null spaces of correlation matrices. *Linear Algebra and its Applications*, *368*, 129–157.

Bernard, C., Rüschendorf, L., Vanduffel, S., & Wang, R. (2017). Risk bounds for factor models. *Finance and Stochastics*, *21*(3), 631–659.

Bertsimas, D., & Copenhaver, M. S. (2018). Characterization of the equivalence of robustification and regularization in linear and matrix regression. *European Journal of Operational Research*, *270*(3), 931–942.

Bertsimas, D., & Sim, M. (2004). The price of robustness. *Operations Research*, *52*(1), 35–53.

Best, M. J., & Grauer, R. R. (1990). The efficient set mathematics when mean-variance problems are subject to general linear constraints. *Journal of Economics and Business*, *42*(2), 105–120.

Bodnar, T., Parolya, N., & Schmid, W. (2018). Estimation of the global minimum variance portfolio in high dimensions. *European Journal of Operational Research*, *266*(1), 371–390.

Bonnans, J. F., & Shapiro, A. (2000). *Perturbation analysis of optimization problems*. Springer.

Boyd, S., & Vandenberghe, L. (2004). *Convex optimization*. Cambridge University Press.

Cai, J., Jiao, Z., & Mao, T. (2025). Worst-case values of target semi-variances with applications to robust portfolio selection. *European Journal of Operational Research*, *327*(3), 905–921.

Delorme, C., & Poljak, S. (1993). Combinatorial properties and the complexity of a max-cut approximation. *European Journal of Combinatorics*, *14*(4), 313–333.

DeMiguel, V., Garlappi, L., Nogales, F. J., & Uppal, R. (2009). A generalized approach to portfolio optimization: Improving performance by constraining portfolio norms. *Management Science*, *55*(5), 798–812.

El Ghaoui, L., Oks, M., & Oustry, F. (2003). Worst-case value-at-risk and robust portfolio optimization: A conic programming approach. *Operations Research*, *51*(4), 543–556.

Fan, J., Zhang, J., & Yu, K. (2012). Vast portfolio selection with gross-exposure constraints. *Journal of the American Statistical Association*, *107*(498), 592–606.

Ghahtarani, A., Saif, A., & Ghasemi, A. (2022). Robust portfolio selection problems: A comprehensive review. *Operational Research*, *22*(4), 3203–3264.

Goldfarb, D., & Iyengar, G. (2003). Robust portfolio selection problems. *Mathematics of Operations Research*, *28*(1), 1–38.

Gregory, C., Darby-Dowman, K., & Mitra, G. (2011). Robust optimization and portfolio selection: The cost of robustness. *European Journal of Operational Research*, *212*(2), 417–428.

Ho, M., Sun, Z., & Xin, J. (2015). Weighted elastic net penalized mean-variance portfolio design and computation. *SIAM Journal on Financial Mathematics*, *6*(1), 1220–1244.

Jagannathan, R., & Ma, T. (2003). Risk reduction in large portfolios: Why imposing the wrong constraints helps. *The Journal of Finance*, *58*(4), 1651–1683.

Kim, W. C., Kim, M. J., Kim, J. H., & Fabozzi, F. J. (2014). Robust portfolios that do not tilt factor exposure. *European Journal of Operational Research*, *234*(2), 411–421.

Kolm, P. N., Tütüncü, R., & Fabozzi, F. J. (2014). 60 years of portfolio optimization: Practical challenges and current trends. *European Journal of Operational Research*, *234*(2), 356–371.

Laurent, M., & Poljak, S. (1995). On a positive semidefinite relaxation of the cut polytope. *Linear Algebra and its Applications*, *223–224*, 439–461.

Laurent, M., & Poljak, S. (1996). On the facial structure of the set of correlation matrices. *SIAM Journal on Matrix Analysis and Applications*, *17*(3), 530–547.

Lobo, M. S., & Boyd, S. (2000). *The worst-case risk of a portfolio* [Technical report]. Stanford University.

Malevergne, Y., & Sornette, D. (2007). Self-consistent asset pricing models. *Physica A: Statistical Mechanics and its Applications*, *382*(1), 149–171.

Markowitz, H. (1952). Portfolio selection. *The Journal of Finance*, *7*(1), 77–91.

Packham, N., & Woebbeking, C. F. (2019). A factor-model approach for correlation scenarios and correlation stress testing. *Journal of Banking & Finance*, *101*, 92–103.

Pham, H., Wei, X., & Zhou, C. (2022). Portfolio diversification and model uncertainty: A robust dynamic mean-variance approach. *Mathematical Finance*, *32*(1), 349–404.

Politis, D. N., & Romano, J. P. (1992). A circular block-resampling procedure for stationary data. In R. LePage & L. Billard (Eds.), *Exploring the limits of bootstrap* (pp. 263–270). Wiley.

Saunderson, J., Chandrasekaran, V., Parrilo, P. A., & Willsky, A. S. (2012). Diagonal and low-rank matrix decompositions, correlation matrices, and ellipsoid fitting. *SIAM Journal on Matrix Analysis and Applications*, *33*(4), 1395–1416.

Sharpe, W. F. (1963). A simplified model for portfolio analysis. *Management Science*, *9*(2), 277–293.

Waga, M., Valladão, D., & Street, A. (2025). Robust portfolio optimization meets Arbitrage Pricing Theory. *European Journal of Operational Research*, *326*(3), 558–568.

# Supplementary material for “The Price of Protection Against Adverse Residual Correlations”

William S. Smyth

*School of Computing, Engineering and Intelligent Systems, Ulster University, UK*

---

---

This supplement contains further theoretical results, the details of the four-stock example, the construction of the equity application and further results for it. The proofs of the results stated in the paper are in the paper and its appendices. Sections, equations, tables, figures and propositions of the supplement carry the prefix S. Numbers without that prefix refer to the paper.

## S1. Additional theory for Sections 2 and 3

### *S1.1. The stress limit as a mixture of correlation matrices*

For $S = W$, the objective in (18) is the maximum variance over residual correlations of the form $(1 - \theta)K_0 + \theta K$ with $K \in \mathcal{K}$, while for $S = U$ it is the corresponding upper bound. The mixture resembles a contamination neighbourhood (Huber, 1964) in which the unknown component ranges over admissible correlation matrices. Any shrinkage used in estimating $K_0$ precedes the choice of the stress limit and concerns the statistical estimation of residual dependence.

### *S1.2. Two consequences of Proposition 1*

Two consequences of (11) are worth recording. If the long side or the short side carries more than half of the total residual weight, subtracting a nonzero multiple of the index strictly reduces weighted gross exposure. Even when zero is a median, the unrestricted maximum can be out of reach if a single asset that is not held is too large for the others not held to balance. That possibility is ruled out whenever at least two assets are not held and none of them accounts for more than half of $w_0$, since the lower inequality in (11) then holds automatically.

### *S1.3. Accuracy of the simple coefficient and of the penalised problem*

Let $\eta_0$ be the coefficient in (21). For any partition with discrepancy $\widetilde{\Delta}$,

$$0 \leq \eta_* - \eta_0 = \eta_*(\Delta/R)^2 \leq (\widetilde{\Delta}/R)^2.$$

A single partition with a small discrepancy can thus certify the accuracy of $\eta_0$, irrespective of how many partitions are available. For equal $w_i$ the result depends on parity. If $N$ is even then $\Delta = m$ and $H = L^2$ for every portfolio, whereas for odd $N$ we have $\Delta = 0$ and $\eta_* = 1 - 1/(N - 1)^2$. Equal *index* weights generally leave the $w_i$ unequal because residual volatilities differ.

The two coefficients are related by $\eta_* = \eta_0 R^2/(R^2 - \Delta^2)$, and the factor $R^2/(R^2 - \Delta^2)$ has an interpretation in the theory of the maximum-cut problem. Consider the complete graph on the assets other than $j$, with weight $w_i w_k$ on the edge between assets $i$ and $k$. A partition of these assets into two groups with total weights $q$ and $R - q$ cuts edges of total weight $q(R - q) = [R^2 - (R - 2q)^2]/4$, so the largest cut is $(R^2 - \Delta^2)/4$. When the remaining weights are balanced, the semidefinite bound on the largest cut is $R^2/4$, and Delorme and Poljak (1993, Corollary 5.1) show that the ratio of this bound to the largest cut is at most 9/8. Hence

$$\eta_0 \leq \eta_* \leq \tfrac{9}{8}\,\eta_0$$

whenever no remaining weight exceeds the sum of the other remaining weights. The upper limit is attained when the remaining weights are three equal weights.

The bound also controls the cost of a penalised approximation. Let $v_\theta^U$ be the minimum value of (18) with $S = U$ and let $v_\theta^W$ be its exact counterpart with $S = W$. If $\hat{x}$ attains $v_\theta^U$, then

$$\eta_* v_\theta^U \leq v_\theta^W \leq (1 - \theta) B(\hat{x}) + \theta W(\hat{x}) \leq v_\theta^U.$$

The inequalities follow by applying (20) pointwise. For a proportional reduction, the guarantee also depends on the stress at the starting portfolio.

### *S1.4. Remarks on Theorem 2*

If $L(\hat{x}) = 0$, the two residual terms vanish and have zero derivative. The admissible signs in (24) are the same for any median. Indeed, $w^\top s = 0$ implies $s^\top D\hat{x} = s^\top y_z$ for every $z$. Equality with $L(\hat{x})$ forces the correct signs at every minimising $z$.

Only tied assets can have positive lengths in (26). With a single tie the condition requires a perfect signed partition of the weights, and with two ties it requires equal lengths. Further ties allow more freedom to close the polygon. They can arise from zero positions at a zero median or from a stress limit that places several assets at a common multiple of their index weights. Proposition 1 permits any closing configuration, whereas Theorem 2 requires one compatible with the first-order conditions for optimality.

### *S1.5. An example with several multipliers*

The following example shows why part (b) of Theorem 2 leaves the multiplier free. Take four assets with equal index weights, $c = \mathbf{1}$ and $D = \operatorname{diag}(1, \frac{1}{2}, 1, 1)$, so that $\sigma_I = 1$ and $w = \frac{1}{4}(1, \frac{1}{2}, 1, 1)$. Let the fitted residual correlation matrix be the Gram matrix of the unit vectors

$$r_1 = e_1, \qquad r_2 = e_2, \qquad r_3, r_4 = -\tfrac{1}{2} e_1 - \tfrac{1}{4} e_2 \pm \tfrac{\sqrt{11}}{4} e_3,$$

which satisfy $r_1 + \frac{1}{2} r_2 + r_3 + r_4 = 0$. Let the mandate consist of the fully invested portfolios

$$x(t) = (\tfrac{1}{2}, 0, \tfrac{1}{4}, \tfrac{1}{4}) + t\,(0, 1, -\tfrac{2}{5}, -\tfrac{3}{5}), \qquad |t| \leq \tfrac{1}{20}.$$

Along this segment $c^\top x = 1$ and $B = \frac{69}{64} + \frac{1}{16} t + \frac{21}{25} t^2$, so that the starting portfolio is $x_0 = x(-\frac{25}{672})$.

At $t = 0$ the weighted median is $z = 1$ and $L = \frac{3}{8}$, and assets 3 and 4 are tied. The admissible sign coefficients have $s_1 = 1$, $s_2 = -1$ and $s_3 + s_4 = -\frac{1}{2}$. Condition (26) involves the two tied assets alone and requires $|s_3| = |s_4|$, so that $s_3 = s_4 = -\frac{1}{4}$. Proposition 1 then gives $W = U = \frac{73}{64}$ at $t = 0$, and we take the stress limit $\bar{S} = \frac{73}{64}$.

The bound $U$ has a kink along the segment at $t = 0$, because two assets are tied at the median. Its slopes there form the interval $[-\frac{3}{10}, -\frac{3}{40}]$, whose elements are $\frac{3}{20}(s_3 - 1)$ for the admissible values $-1 \leq s_3 \leq \frac{1}{2}$. Every admissible matrix that attains the worst case at $t = 0$ yields the sign coefficients $s_3 = s_4 = -\frac{1}{4}$, by the proof of part (a) in Appendix A of the paper, so that $W$ is differentiable there with derivative $-\frac{3}{16}$. Both functions are convex and decreasing at $t = 0$. Each limit therefore excludes $t < 0$ and admits small positive $t$, the hypotheses of part (b) hold, and since $B$ increases for $t \geq 0$ the portfolio $x(0)$ solves both the problem with $U$ and the problem with $W$.

The multipliers of the problem with $U$ are the solutions of $\frac{1}{16} + \frac{3}{20} \nu (s_3 - 1) = 0$ with $s_3$ admissible, namely $\frac{5}{24} \leq \nu \leq \frac{5}{6}$, and each of them determines $s_3 = 1 - 5/(12\nu)$. Condition (26) holds only for $s_3 = -\frac{1}{4}$, that is for $\nu = \frac{1}{3}$ and $\theta = \frac{1}{4}$, which is the multiplier of the problem with $W$. At every other multiplier of the problem with $U$ the conditions fail, although the portfolio is optimal for the exact problem. A check that uses the multiplier returned by a solver can therefore be undecided when the test of part (b) succeeds.

### *S1.6. The least attainable stress without a gross limit*

Under full investment alone, the minimum of $W$ determines the lowest feasible stress limit. We derive that boundary and identify the circumstances in which replacing $W$ by $U$ excludes the exact minimum.

Set $\zeta = D^{-1}(\mathbf{1} - b)$ and $Y = (I - ab^\top)D^{-1}$. Then $w^\top \zeta = 0$, $\mathbf{1}^\top Y = \zeta^\top$, $b^\top Y = 0$ and $Y^\top V(K) Y = K$. If $\zeta = 0$, index exposure is fixed at unity and the index minimises $W$. Otherwise put

$$\tau_0 = \max_i \zeta_i^2, \qquad \tau_* = \min\{\tau \geq \tau_0 :\ (w_i \sqrt{\tau - \zeta_i^2})_{i=1}^N \text{ satisfies (3)}\}. \tag{S1}$$

Continuity and strict balance ensure that the minimum exists.

**Proposition S1** (The least attainable stress)**.** *Over fully invested portfolios, the minimum of $W$ is $v_* = (\sigma_I^{-2} + \tau_*)^{-1}$. If $\tau_* = \tau_0$, a minimiser is*

$$x_* = a + \frac{v_* \zeta_j}{d_j}(e_j - a), \qquad \zeta_j^2 = \tau_0,$$

*where $e_j$ is the $j$th unit vector. If $\tau_* > \tau_0$, no combination of the index and one asset attains the minimum.*

*Proof.* For $\tau \geq \tau_0$ the polygon test is equivalent to the existence of $K \in \mathcal{K}$ with $\tau K \succeq \zeta\zeta^\top$. The difference must annihilate $w$ and have diagonal $\tau - \zeta_i^2$. Conversely these properties of a positive semidefinite difference suffice to construct $K$. The condition persists at larger $\tau$. At $\tau = \tau_*$ the corresponding matrix yields

$$(\mathbf{1}^\top x)^2 = (b^\top x + \zeta^\top D x)^2 \leq (\sigma_I^{-2} + \tau_*) x^\top V(K) x.$$

A portfolio $a + t(e_i - a)$ has variance $\sigma_I^2[1 - t(1 - b_i)]^2 + t^2 d_i^2$ for every admissible $K$. Minimising in $t$ and $i$ gives $(\sigma_I^{-2} + \tau_0)^{-1}$ and proves the first case.

In the second case all lengths are strictly positive. At the first feasible $\tau = \tau_*$ the longest side, say $k$, equals the sum of the others. Set $v_i = \sqrt{\tau - \zeta_i^2}$ except $v_k = -\sqrt{\tau - \zeta_k^2}$. Then $w^\top v = 0$ and $K_* = (\zeta\zeta^\top + vv^\top)/\tau$ is admissible. Define

$$\Omega = \operatorname{diag}(w_i/v_i), \qquad b_0 = \zeta^\top \Omega \zeta, \qquad u = \Omega\zeta/b_0.$$

The quadratic form of $\Omega$ is positive semidefinite on $w^\perp$. Indeed, for $y \perp w$,

$$w_k^2 y_k^2 = \left( \sum_{i \neq k} w_i y_i \right)^2 \leq (-w_k v_k) \sum_{i \neq k} w_i y_i^2 / v_i.$$

Equality requires $y$ proportional to $v$. If $\zeta$ were proportional to $v$, all $v_i^2$ would be equal, contrary to strict balance of $w$. Hence $b_0 > 0$. Also $b_0 = \tau \operatorname{tr} \Omega$ since $\sum_i w_i v_i = 0$. Write any $K \in \mathcal{K}$ as $\sum_r y_r y_r^\top$ with $y_r \perp w$. Cauchy–Schwarz for the restricted form gives

$$u^\top K u = \sum_r \frac{(\zeta^\top \Omega y_r)^2}{b_0^2} \leq \frac{\operatorname{tr}(\Omega K)}{b_0} = \frac{1}{\tau}.$$

Since $\zeta^\top u = 1$, the portfolio $v_*(\sigma_I^{-2} a + \tau Y u)$ is fully invested and has variance at most $v_*^2(\sigma_I^{-2} + \tau) = v_*$ for every admissible matrix. The lower bound establishes optimality. $\square$

For comparison, $|\zeta^\top D x| \leq \sqrt{\tau_0}\, L(x)$ since $\zeta^\top w = 0$. The same Cauchy–Schwarz argument shows that the minimum of $U$ is $(\sigma_I^{-2} + \tau_0)^{-1}$, achieved by the best index-plus-one-asset position. When $\tau_* > \tau_0$, enforcing the upper bound at the exact minimum would incorrectly suggest infeasibility. A stress limit close to this boundary is therefore handled with the exact formulation of Section 3.4.

## S2. Computing the coefficients of Section 4

Formula (34) gives $M$ when the critical cone is a subspace and $S$ is differentiable at $x_0$. For a zero marginal cost direction satisfying $\chi > 0$, the reciprocal of the limiting ratio in (33) is the squared cosine of the angle between that direction and the best critical direction in this inner product. At a kink, minimise the right side of (34) over $\psi \in \partial S(x_0)$. Indeed, $-S_0'(u) = \min_{\psi \in \partial S(x_0)} -\psi^\top u$. The two compact convex sets of subgradients and admissible directions allow the bilinear minimax interchange (Sion, 1958). Maximising a linear form on the ellipsoid then gives the formula. For a general cone use (29).

With full investment and a binding gross limit $G > 1$ under strict complementarity, let $J$ contain the nonzero positions. In the absence of other restrictions a critical direction satisfies $u_{J^c} = 0$ and $\mathbf{1}^\top u_J = \operatorname{sgn}(x_{0,J})^\top u_J = 0$. Put $A_J = [\mathbf{1}, \operatorname{sgn}(x_{0,J})]$, $V_J = V_{JJ}$ and $H_J = (A_J^\top V_J^{-1} A_J)^{-1}$. On this face,

$$x_J(g) = V_J^{-1} A_J H_J (1, g)^\top, \qquad \mu = -2 e_2^\top H_J (1, G)^\top, \tag{S2}$$

where $e_2 = (0, 1)^\top$. The first identity solves the two equality constraints, and the second follows by differentiating $(1, g) H_J (1, g)^\top$ in the direction of decreasing $g$. Thus $(u_G)_J$ is the negative of the second column of $V_J^{-1} A_J H_J$. When the median is zero, the tied zero positions remain fixed on this face, so the restricted derivative can be unique even where the full gradient is not.

For $S = W$, take a matrix $K_*$ that attains the residual worst case at $x_0$. Then

$$\psi_{K_*} = 2cc^\top x_0 + 2DK_*Dx_0 \in \partial W(x_0).$$

All maximisers give the same value in (34) if their gradients agree on the subspace. Otherwise the projection must be minimised over the active gradients, and the one-sided derivative along a prescribed direction is the largest of their directional derivatives. The active matrices form a convex set, so their gradients already include all convex combinations.

For $S = U$ write $\psi = 2cc^\top x_0 + 2L(x_0)Ds$, with $s$ satisfying (24). Maximisation of $\nu$ in Proposition 3 then reduces to a linear programme in $\nu$, $\nu s$ and the mandate multipliers.

## S3. The four-stock example

This section illustrates the adjustment paths in the example of Section 5 and derives the largest reduction that each policy can attain there. The notation is that of the paper.

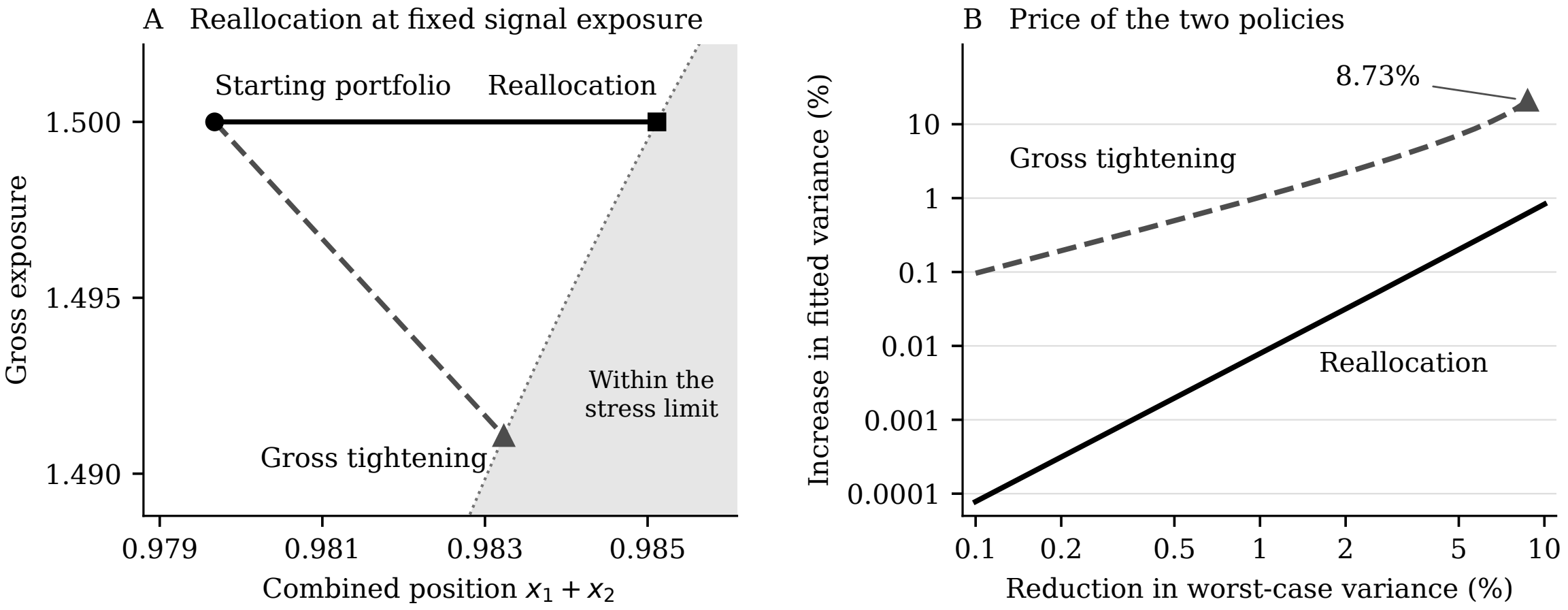

Figure S1: Adjustment paths and fitted costs in the four-stock example. Panel A traces the holdings from the starting portfolio to a 1% reduction in stress at fixed signal exposure. Panel B, on logarithmic scales, shows costs up to the largest attainable reduction for gross tightening and up to 10% for reallocation.

### *S3.1. Largest reduction attainable by gross tightening*

For a gross limit $G' \in [1, 1.50]$ the fitted optimum is $g = G'$ and $t = \min\{t_0(G'), (1 + G')/2\}$. To verify this, note that every feasible portfolio satisfies $g \leq G'$ and $t \leq (1 + G')/2$. At the stated point $B_g < 0$, while $B_t$ vanishes or is negative at the upper bound on $t$. The point is feasible, so it minimises $B$ even over this larger region. Stock 3 reaches zero at $G' = 265/221$.

The stress minimum on this path occurs earlier, when $x_2 = x_3$, at $G' = 1243/900 \simeq 1.3811$. Below this crossing $L = 2t - 1$, and above it $L = g - t + 0.7$. Substitution into $9\beta^2 + L^2$ gives a negative derivative with respect to $G'$ below the crossing and a positive one above it. At the crossing $t = 2773/2700$, $W = 2730529/1822500$ and $B = 2128249/1822500$. The largest reduction is therefore 8.73%, at a cost of 20.86% in fitted variance. At the long-only limit stress is 1.98 times its starting value.

### *S3.2. Largest reduction attainable by reallocation*

Reallocation achieves the reduction of 8.73% at a fitted cost of 0.63% and a reduction of 10% at a cost of 0.83%. Its largest possible reduction is 15.32%, at $g = 1.50$ and $t = 16/15$. To see this, note that near that point $L$ is the larger of $g - t + 0.7$ and $2t - 1$. The two branches of $W$ have opposite partial derivatives in $t$. Their gradients therefore admit a convex combination with zero $t$ component. Its $g$ component is the derivative along $t = (g + 1.7)/3$, namely $-15\beta + 4L/3 < 0$. Since every feasible portfolio has $g \leq 1.50$, this subgradient proves global optimality.

## S4. Construction of the equity application

This section specifies the design of the application in Section 6. Everything used at a decision is known at the close of trading on the decision date.

### *S4.1. Calendar and eligibility*

The return panel has 6,286 trading sessions from 22 December 2000 to 22 December 2025. A decision is taken every 22 sessions. The first of the 263 decisions is on 23 December 2002 and the last is on 19 November 2025. The same rule is applied at every decision.

A stock is eligible at a decision if it is a member of the S&P 500 at the close on that date and has 500 valid consecutive daily returns ending at that close. Returns are simple total returns in decimal units. A return is treated as invalid if it is not finite or if its absolute value exceeds 10. We also require the variance of the last 22 returns, computed with divisor 22, to exceed $10^{-14}$. Over the sample 1,072 securities pass the return screen at least once, and 962 of them also meet the membership requirement at a decision.

### *S4.2. Selection of the two groups*

Suppose that $n$ stocks are eligible. We regress the 500 returns of each stock on a constant and the equally weighted return of the $n$ stocks, and we compute the sample correlations of the residuals. For each stock we average its nine highest residual correlations with other stocks. The first group consists of the stock with the highest average and the nine stocks that enter that average.

For each remaining stock we then average its residual correlations with the ten members of the first group. We retain the $\lceil n/5 \rceil$ stocks with the lowest averages and apply the first rule within this list, using the same residuals, to obtain the second group. Ties are broken by the order of the stocks in the input file. A stock can be selected at more than one decision, and 171 distinct securities are selected over the sample.

The portfolio model is then fitted afresh to the latest 120 returns on the twenty selected stocks, with $a = \mathbf{1}/20$.

### *S4.3. Covariance estimation and the three fitted models*

Let $X$ be the $T \times N$ matrix of centred training returns, with $T = 120$ and $N = 20$. Write $S_T = X^\top X/T$, $f = Xa$, $v = f^\top f/T$, $b = X^\top f/(Tv)$ and $S_e = S_T - vbb^\top$. Set $d_{T,i} = \sqrt{(S_e)_{ii}}$, $D_T = \operatorname{diag}(d_{T,i})$ and $\hat{w} = D_T a/\|D_T a\|_2$. The target for the residual correlation matrix is

$$
\begin{aligned}
q &= \{\operatorname{diag}(1 - 2\hat{w}_i^2) + \hat{w}\hat{w}^\top\}^{-1}\hat{w}, \\
P &= I - \hat{w}q^\top - q\hat{w}^\top + 2\operatorname{diag}(\hat{w}_i q_i).
\end{aligned}
\tag{S3}
$$

Among symmetric matrices with unit diagonal that annihilate $\hat{w}$, the matrix $P$ is closest to the identity in Frobenius norm. When the residual weights are equal its off-diagonal entries are $-1/(N-1)$, which is $-1/19$ for twenty stocks. Equal index weights give equal residual weights only if the residual volatilities also coincide.

The Lagrange multiplier correction to the off-diagonal entry $ij$ is $-\hat{w}_i q_j - q_i \hat{w}_j$, so that imposing $P\hat{w} = 0$ gives the system in (S3). The system matrix has quadratic form $\sum_{i<j}(q_i\hat{w}_j + q_j\hat{w}_i)^2$, which is strictly positive for nonzero $q$ when $N \geq 3$ and the weights are positive. We check that $P$ is positive semidefinite and has the required null direction before it is used.

For the shrinkage intensity, put $E_{ti} = X_{ti}^2$, $Z_{ti} = X_{ti}f_t$ and $\Psi = (E^\top Z/T)\operatorname{diag}(b)$. Denoting the elementwise product by $\circ$, we obtain

$$
\begin{aligned}
\Pi &= E^\top E/T - S_T \circ S_T - \Psi - \Psi^\top \\
&\quad + (Z^\top Z/T) \circ (bb^\top) + (vbb^\top) \circ S_T, \qquad \lambda = \left[\frac{\sum_{i \neq j} \Pi_{ij}}{T \sum_{i \neq j} (S_e)_{ij}^2}\right]_{[0,1]},
\end{aligned}
$$

where the brackets clip to the unit interval. The off-diagonal calculation follows the single-index shrinkage rule of Ledoit and Wolf (2003, Section 2.6). For an intensity $\lambda$ the fitted covariance matrix is

$$
V = \frac{T}{T-1}\{vbb^\top + (1-\lambda)S_e + \lambda D_T P D_T\}.
$$

The factor $T/(T-1)$ restores the usual divisor $T-1$ and rescales all fitted variances together. Accordingly we use $\sigma_I^2 = Tv/(T-1)$ and $D = \sqrt{T/(T-1)}D_T$ in the stress calculation. The reference model uses $\lambda = 1$, the estimated-shrinkage model uses the estimated intensity, and the sample model uses $\lambda = 0$. The three models share $a$, $c$ and $D$. They therefore share the set $\mathcal{K}$ and assign the same worst-case variance to any given portfolio, and the stress limit $W(x_0)/2$ of the reference starting portfolio is applied to all three.

### *S4.4. Numerical methods*

We solve (28) for $W(x_0)$ and for the exact allocations. The path of gross tightening is followed segment by segment as described in Section 3.4, and the move towards the index uses (15).

To apply the optimality condition for a stress limit $\bar{S}$, we solve the quadratic problem under $U(x) \leq \bar{S}$ with a second-order cone constraint. We record the positions that are tied at the weighted median, the signs of the other positions relative to the median and the active gross constraints. On this face $L$ is linear. For each trial multiplier $\nu$ we solve the equality-constrained quadratic problem for $B + \nu U$, find the positive root of $U(x(\nu)) = \bar{S}$ and recover the free sign coefficients from stationarity. With $\ell_i = w_i\sqrt{1 - s_i^2}$ we then compute the normalised margin

$$
\rho = \frac{\sum_i \ell_i - 2\max_i \ell_i}{\sum_i w_i}.
$$

The condition is counted as verified when $\rho \geq 0$ and the sign conditions, balance, a positive multiplier of the stress limit, primal feasibility, complementarity and stationarity all hold. For the reference model at the 50% requirement the residuals of the stationarity equations and of the balance condition are below $2 \times 10^{-13}$ in absolute value, the relative residual of the stress limit is below $10^{-14}$, and the smallest margin $\rho$ is 0.0051.

For the local comparison of Section 4, the dual of (28) supplies an adverse matrix $K_*$ and hence a subgradient of $W$ at $x_0$. We project this subgradient on the critical face to obtain $M$, and we check the slopes $\chi$ along the two directions against one-sided differences of $W$. For the finite reductions both policies are solved afresh. All 526 pairs of solutions meet the intended stress level to within a relative error of $10^{-7}$.

Residuals of this size are at the level of rounding error, and they vary slightly from one computer to another. The same applies wherever we report the difference between two calculations that should agree, as in the errors of Table 3, where the last digit can differ. The counts, prices and reductions that we report are not affected.

### *S4.5. Realised variance and intervals*

For each portfolio we apply the weights chosen at the decision to the next 22 daily returns and compute the sample variance of the portfolio return with divisor 21. Annualised volatility is $100\sqrt{252\,\bar{v}}$, where $\bar{v}$ is the mean of these variances over the decisions concerned. Complete returns for all twenty stocks are available after 257 of the 263 decisions. Table S1 lists the other six. They affect the comparisons of realised variance only, and no decision date or selection is changed on their account.

Table S1: Decisions without a complete record of the following 22 sessions, and whether reallocation meets the 50% requirement

| Decision | Requirement met | Decision | Requirement met |
|---|---|---|---|
| 26 October 2006 | Yes | 28 May 2010 | No |
| 13 September 2007 | Yes | 6 December 2019 | Yes |
| 2 December 2008 | Yes | 23 December 2020 | No |

Of the 209 decisions at which reallocation meets the 50% requirement, four are in Table S1, which leaves 205 for the comparisons of realised variance. For percentage changes in mean realised variance we resample circular blocks of 24 consecutive decisions (Politis & Romano, 1992), jointly across the portfolios being compared. Intervals are the 2.5th and 97.5th percentiles of 10,000 draws.

## S5. Further results for the equity application

This section reports the results that support Section 6. Prices are percentages of the fitted variance of the starting portfolio, $100[B(x)/B(x_0) - 1]$, and reductions in realised variance are $100(1 - \bar{v}_1/\bar{v}_0)$ for the mean realised variances $\bar{v}_1$ with the stress limit and $\bar{v}_0$ without it.

### *S5.1. Reductions of different sizes*

Table S2 gives the number of decisions at which each policy meets required reductions of 10%, 30%, 50% and 70% in exact worst-case variance, together with the median price of reallocation. The last column gives the number of decisions at which the optimality condition of Theorem 2 is verified with the multiplier and sign coefficients obtained from the solution of the problem with $U$. At the other decisions that check is undecided and the exact semidefinite solution is used.

Table S3 applies the test of (23). At each decision the minima of $U$ and of $J$ over the mandate are computed once and compared with the four stress limits. The minimum of $U$ is within the limit at every decision at which the requirement can be met, and the minimum of $J$ is above the limit at every other decision. The two minima differ by 0.18% of the least attainable worst-case variance at the median decision and by 2.2% at most, and no limit lies within 0.07% of the minimum that decides it.

Table S2: Decisions at which each policy meets the required reduction, out of 263, and the price of reallocation

| Required reduction | Reallocation | Towards the index | Gross tightening | Median price of reallocation (%) | Condition verified |
|---:|---:|---:|---:|---:|---:|
| 10% | 263 | 263 | 255 | 1.41 | 188 |
| 30% | 259 | 237 | 207 | 14.40 | 242 |
| 50% | 209 | 159 | 18 | 43.29 | 209 |
| 70% | 56 | 21 | 0 | 66.90 | 56 |

The median price is taken over all decisions at which reallocation meets the requirement.

Table S3: Whether each requirement can be met, decided by the two bounds, out of 263 decisions

| Required reduction | Can be met | Shown by the minimum of $U$ | Cannot be met | Shown by the minimum of $J$ | Undecided |
|---:|---:|---:|---:|---:|---:|
| 10% | 263 | 263 | 0 | 0 | 0 |
| 30% | 259 | 259 | 4 | 4 | 0 |
| 50% | 209 | 209 | 54 | 54 | 0 |
| 70% | 56 | 56 | 207 | 207 | 0 |

The second and fourth columns are obtained from the exact semidefinite programme. The third column counts the decisions at which the minimum of $U$ over the mandate does not exceed the stress limit, and the fifth those at which the minimum of $J$ exceeds it.

Table S4 allows the manager to choose, at each decision, the cheaper of gross tightening and the move towards the index. The price of the choice is the lower of the two prices, and a route that cannot meet the requirement is not available. Reallocation costs less than the choice at every decision at which the choice is available, for every size of reduction.

Table S4: Choosing between gross tightening and the move towards the index

| Required reduction | Both routes | Index only | Gross only | At least one route | Reallocation alone | Median saving (%) |
|---:|---:|---:|---:|---:|---:|---:|
| 10% | 255 | 8 | 0 | 263 | 0 | 44.23 |
| 30% | 201 | 36 | 6 | 243 | 16 | 22.69 |
| 50% | 15 | 144 | 3 | 162 | 47 | 27.20 |
| 70% | 0 | 21 | 0 | 21 | 35 | 20.53 |

The first four columns count the decisions at which the simpler routes meet the requirement. Reallocation alone counts the decisions at which reallocation meets it and neither simpler route does. The saving is $100(1 - \pi_R/\pi)$, where $\pi$ is the price of the cheaper available route, and its median is taken over the decisions at which at least one route is available.

At the 50% requirement the median prices on the 162 decisions at which a simpler route is available are 28.20% for reallocation and 41.31% for the cheaper route. The median difference is 9.44 percentage points and the smallest difference is 0.51 percentage points.

### *S5.2. The optimality condition under each fitted model*

Table S5 applies the optimality condition at the 50% requirement under each of the three fitted models of Section S4.3, with the same stress limit at each decision. The condition is verified at every decision for every model. The last column compares the price obtained with the bound with the price obtained by solving the exact semidefinite programme separately.

Table S5: Optimality condition at the 50% requirement under each fitted model

| Fitted model | Decisions at which the requirement is met | Condition verified | Largest difference in price (pp) |
| --- | ---: | ---: | ---: |
| Reference (full shrinkage) | 209 | 209 | $2.69 \times 10^{-5}$ |
| Estimated shrinkage | 209 | 209 | $1.01 \times 10^{-5}$ |
| Sample covariance | 209 | 209 | $4.32 \times 10^{-7}$ |

The last column is the largest absolute difference, in percentage points of fitted variance, between the price obtained with the bound and the price obtained from the exact semidefinite programme.

### *S5.3. Accuracy of the local predictions*

Table S6 gives the distribution over decisions of the error of the predicted ratio $\pi_G/\pi_R$ in Table 3. If the predicted ratio is $q$ and the solved ratio is $q_f$, the error is $100|q/q_f - 1|$.

Table S6: Errors of the predicted price ratios for small reductions

| | | | Error (%) | | Decisions with error | |
| --- | ---: | ---: | ---: | ---: | ---: | ---: |
| Gross limit | Reduction | Decisions | Median | 90th percentile | below 1% | above 10% |
| Binding | 0.10% | 183 | 0.156 | 2.864 | 148 | 8 |
| Binding | 0.03% | 183 | 0.043 | 0.654 | 172 | 1 |
| Slack | 0.10% | 80 | 0.033 | 0.894 | 72 | 4 |
| Slack | 0.03% | 80 | 0.009 | 0.075 | 78 | 1 |

### *S5.4. Realised variance by size of reduction*

Table S7 reports the reduction in realised variance under the reference model for each required reduction in worst-case variance. The reduction in realised variance increases with the protection required, both on the decisions at which each requirement can be met and on the 56 decisions at which all four can be met.

Table S7: Realised variance under the reference model by size of required reduction

| | | | Reduction in realised variance (%) | | |
| ---: | ---: | ---: | ---: | ---: | ---: |
| Required reduction | Decisions with requirement met | Decisions with lower realised variance | On those decisions | On the same 56 decisions | Over all 257 decisions |
| 10% | 257 | 228 | 5.61 | 6.68 | 5.61 |
| 30% | 253 | 237 | 16.72 | 19.81 | 16.19 |
| 50% | 205 | 192 | 30.64 | 31.95 | 24.70 |
| 70% | 56 | 52 | 38.99 | 38.99 | 7.64 |

The second column counts decisions with complete subsequent returns at which reallocation meets the requirement. The fifth column uses the 56 decisions at which all four requirements can be met. The last column retains the starting portfolio at the decisions at which the requirement cannot be met.

### *S5.5. Estimation windows*

Table S8 repeats Table 4 with estimation windows of 60 and 30 sessions in place of 120. Within each window the stress limit is half the exact worst-case variance of the starting portfolio of the reference model, and it is the same for the three fitted models. The selection of the two groups is unchanged.

Table S8: Price and realised risk under one stress limit and three fitted models, by estimation window

| | | | Median | Realised volatility (%) | | Change |
|---:|:---|---:|---:|---:|---:|---:|
| Sessions | Fitted model | Decisions | price (%) | Before | At the limit | (%) |
| 120 | Reference | 205 | 42.97 | 28.39 | 23.64 | −30.64 |
| 120 | Estimated shrinkage | 205 | 9.66 | 20.67 | 21.32 | 6.36 |
| 120 | Sample covariance | 205 | 10.73 | 20.70 | 21.37 | 6.63 |
| 60 | Reference | 209 | 35.92 | 25.18 | 21.10 | −29.78 |
| 60 | Estimated shrinkage | 209 | 14.00 | 18.51 | 19.19 | 7.52 |
| 60 | Sample covariance | 209 | 17.11 | 18.59 | 19.22 | 6.91 |
| 30 | Reference | 200 | 35.78 | 21.87 | 18.79 | −26.18 |
| 30 | Estimated shrinkage | 200 | 18.48 | 17.88 | 17.80 | −0.86 |
| 30 | Sample covariance | 200 | 26.42 | 18.18 | 17.92 | −2.77 |

Decisions are those with complete subsequent returns at which the requirement is met. Change is the percentage change in mean realised variance when the stress limit is imposed, and a negative value is a reduction.

Among the portfolios that comply with the stress limit, those of the estimated-shrinkage model have mean realised variance below that of the reference model by 18.69% with 120 sessions, 17.25% with 60 and 10.23% with 30. The corresponding 95% intervals are [6.96, 25.66], [7.50, 22.73] and [4.59, 15.11].

### *S5.6. Further baskets of stocks*

To form a second basket we remove the twenty stocks selected for the first basket at a decision and apply the selection rule of Section S4 to the remaining eligible stocks. To form a third we remove those forty stocks and apply the rule again. The three baskets have no stock in common at any decision, and they share the calendar. The second and third baskets contain 293 and 384 distinct securities over the sample. Each basket has its own starting portfolio and its own stress limit, which is half the exact worst-case variance of that portfolio.

Table S9: Three baskets under the 50% requirement

| Basket | Decisions with complete returns | Requirement met | Median price (%) | Reduction in realised variance (%) | 95% interval |
|:---|---:|---:|---:|---:|---:|
| First | 257 | 205 | 41.97 | 32.07 | [28.03, 36.66] |
| Second | 257 | 226 | 43.31 | 20.00 | [14.88, 28.00] |
| Third | 250 | 215 | 40.73 | 21.96 | [14.48, 30.99] |

The first two columns use each basket's own decisions. The last three columns use the 175 decisions with complete returns at which all three baskets meet the requirement.

### *S5.7. Gross limits*

Table S10 varies the gross limit of the mandate. Each limit defines its own starting portfolio, and reallocation halves the exact worst-case variance of that portfolio. A gross limit of 100% allows no short positions and leaves little room to reallocate, which is why the requirement is met at few decisions under that limit.

Table S10: Reallocation under five gross limits, 50% requirement, 257 decisions with complete returns

| Gross limit | Requirement met | Median price (%) | Reduction in realised variance (%) | 95% interval | Reduction over all decisions (%) |
|---:|---:|---:|---:|:---:|---:|
| 100% | 38 | 80.58 | 10.72 | [−0.45, 31.45] | 1.38 |
| 125% | 155 | 48.25 | 34.18 | [27.84, 37.56] | 17.47 |
| 150% | 205 | 42.97 | 30.64 | [27.30, 36.11] | 24.70 |
| 175% | 232 | 33.67 | 31.58 | [27.65, 38.16] | 28.32 |
| 200% | 246 | 28.68 | 29.86 | [23.83, 39.30] | 29.19 |

Price and reduction in realised variance use the decisions at which the requirement is met under each limit. The last column retains the starting portfolio at the other decisions.

## References

Delorme, C., & Poljak, S. (1993). Combinatorial properties and the complexity of a max-cut approximation. *European Journal of Combinatorics*, *14*(4), 313–333.

Huber, P. J. (1964). Robust estimation of a location parameter. *The Annals of Mathematical Statistics*, *35*(1), 73–101.

Ledoit, O., & Wolf, M. (2003). Improved estimation of the covariance matrix of stock returns with an application to portfolio selection. *Journal of Empirical Finance*, *10*(5), 603–621.

Politis, D. N., & Romano, J. P. (1992). A circular block-resampling procedure for stationary data. In R. LePage & L. Billard (Eds.), *Exploring the limits of bootstrap* (pp. 263–270). Wiley.

Sion, M. (1958). On general minimax theorems. *Pacific Journal of Mathematics*, *8*(1), 171–176.